\documentclass[aps,prx,twocolumn,amsmath,amssymb,footinbib,showpacs,longbibliography,superscriptaddress]{revtex4-2}

\usepackage{bm}
\usepackage{times}
\usepackage{extarrows}
\usepackage[english]{babel}
\usepackage{latexsym}
\usepackage{graphics}
\usepackage{subfigure}
\usepackage{epsfig}
\usepackage{color}
\usepackage{xcolor}
\usepackage{hyperref}
\usepackage{float}
\usepackage{braket} 
\usepackage[T1]{fontenc}
\usepackage[latin9]{inputenc}
\usepackage{amstext}
\usepackage{amssymb}
\usepackage{graphicx}
\usepackage{esint}
\usepackage{braket}
\usepackage{babel}
\usepackage{amsmath}
\usepackage[normalem]{ulem}
\usepackage[ruled]{algorithm2e}

\hypersetup{
colorlinks=true,
citecolor=blue,
linkcolor=red,
urlcolor=black
}


\newcommand{\think}[1]{{\color{red} {#1}}}

\newcommand{\Er}{E_{\textrm{r}}}

\begin{document}

\title{
Tunneling-probe microscopy scheme of quantum phase landscape in trapped systems
}

\author{ Wenhan Chen }
\affiliation{School of Electronics, Peking University, Beijing 100871, China}

\author{ Yuanzhe Hu }
\affiliation{School of Electronics, Peking University, Beijing 100871, China}

\author{Xuzong Chen}
\homepage{xuzongchen@pku.edu.cn}
\affiliation{School of Computing and Artificial Intelligence, Fuyao University of Science and Technology, Fuzhou 350109, China}
\affiliation{School of Electronics, Peking University, Beijing 100871, China}

\author{Laurent Sanchez-Palencia}
\affiliation{CPHT, CNRS, \'Ecole Polytechnique, Institut Polytechnique de Paris, Palaiseau, France}

\author{ Hepeng Yao }
\homepage{hepeng.yao@pku.edu.cn}
\affiliation{School of Electronics, Peking University, Beijing 100871, China}
\affiliation{State Key Laboratory of Photonics and Communications,
School of Electronics, Peking University, Beijing 100871, China}

\date{\today}

\think{
\begin{abstract}
Quantum gas microscopes have enabled direct observation of spatial atomic distributions and density correlations. Yet tunneling processes, which are central to quantum coherence and do not conserve particle numbers locally, remain difficult to identify. Here we devise a tunneling-probe microscopy scheme based on quench dynamics, which allows to distinguish coexisting phase regions in a trapped system. On the one hand, gapped and gapless regions are separated by a spectral gap. On the other hand, within each spectral region, excitation branches map directly onto the positions where elementary tunneling processes occur. This enables spatial mapping of gapped and gapless regions, and provides a phase-selective tunneling microscope for these systems, in which the spatial resolution is set not by the imaging system but by the spectral energy resolution, which is in turn determined by the duration of the process. Moreover, momentum resolution allows short- and long-range tunneling processes at play during the nonequilibrium dynamics to be discriminated. Combining analytical theory with numerical simulations of Bose-Hubbard and Fermi-Hubbard models, we establish a common framework for this task. We further devise a systematic algorithm to reconstruct real-space images of the phase landscape. By relating global quench dynamics to the locations and distances of microscopic tunneling processes, this approach opens a new route to probing the mechanisms underlying quantum phases and nonequilibrium phenomena in interacting many-body systems.
\end{abstract}
}

\maketitle

\section{Introduction}
Quantum gas microscopy (QGM) has opened a microscopic window into quantum many-body systems by enabling the detection of individual atoms and their correlations with single-site resolution~\cite{bakr2009,sherson2010,haller2015,cheuk2015}. Access to local occupations and their fluctuations reveals the spatial organization of quantum matter
at the constituent particle level.
Furthermore, correlations extracted from repeated joint measurements provide access to collective organization, providing microscopic signatures of many-body order.
These capabilities have enabled observation of emergent antiferromagnetism in correlated fermionic systems~\cite{mazurenko2017},
tracking of correlation spreading following a quantum quench~\cite{cheneau2012},
and, by combining with controlled interference operations, measurement of entanglement entropy~\cite{islam2015}.
QGM has hence become a powerful tool for investigating quantum phases, nonequilibrium dynamics, and
collective behavior in interacting systems.
However, while occupation snapshots
reveal local occupations and two-body density correlations, 
off-diagonal one-body correlations, which characterize quantum coherence effects, are left aside.
Complementary
measurement tools are thus necessary to access such information.
Conventional ones, such as time-of-flight (TOF) imaging probes intersite coherence through momentum distributions~\cite{anderson1995,dalfovo1999,lewenstein2007,bloch-review-2008,giorgini2008,tarruell2018,qihuang2025}.
However, it is a bulk probe, which does not yield information about local coherent processes inside the system.
More generally, such a static momentum distribution does not provide real-space resolved information uniquely, reflecting the phase-information ambiguity associated with the celebrated Pauli problem~\cite{pauli1933}.
Hence, resolving microscopic coherent
processes requires complementary information about which transfer channels contribute at a given excitation energy, where they originate, and over what distances they act. 

Here we show that trapped bosonic and fermionic gases in optical lattices offer a controlled setting for addressing this question within quench spectroscopy.
In
trapped systems, tunneling mediates particle transfer between distant sites and promotes the development of coherence, while interactions and local energy offsets determine the energetic conditions under which these processes occur~\cite{bloch-review-2008,folling2007,ma2011,luhmann2012}. In particular, the coexistence of superfluid or metallic regions with insulating regions supports tunneling processes with distinct intrinsic energy costs within the same sample~\cite{batrouni2002,gemelke2009,jordens2008,schneider2008}, making these systems a natural setting for investigating the connection between spectral features and the spatial origin of particle transfer~\cite{clark2006,clement2009,golovach2009}. 

On the other hand, quench spectroscopy provides
spectral information required for this task. Following a sudden change of the Hamiltonian, the time-dependent response contains frequencies associated with many-body energy transfers~\cite{polkovnikov2011,kollath2007,lauchli2008}. By measuring the momentum distribution evolution after the quench, one can extract these energies and their momentum-dependent spectral weights~\cite{villa2019,villa2020,yu2025,chen2025,millar2026}.
The main result of this work is that
this combination of energy and momentum information permits to identify where the underlying tunneling processes occur and over what distances particles are transferred,
revealing the spatial distribution of coexisting phases in inhomogeneous systems.

More precisely, we develop a momentum-resolved microscope technique for tunneling through quench spectroscopy. In a known confining potential, particle transfer incurs a position-dependent potential energy difference, allowing tunneling locations to be mapped onto distinct excitation energy sectors. Momentum-dependent harmonics provide complementary information about the spatial separations involved. This joint encoding maps spatial discrimination to spectral resolution, thus rejecting the required spatial resolution to the spectral resolution and, consequently, to the quench duration.
We demonstrate the approach within a particle-hole framework and benchmark it with the Bose-Hubbard and Fermi-Hubbard models using density-matrix renormalization group (DMRG) and time-evolving block decimation (TEBD) simulations.
We identify gapless, gapped, and higher-order tunneling signatures, demonstrating the applicability of the approach across different models and particle statistics.
Moreover, we develop an algorithm that uses the inferred spatial information to construct intuitive real-space visualizations of coexisting phase regions, even
when individual lowest-order spectral branches are unresolved.
This reconstruction illustrates how global quench dynamics can reveal the spatial organization of tunneling, providing a route towards spatial characterization through energy and momentum space measurements.

\section{Tunneling spectroscopy in trapped lattice models}
\label{sec.II}

\begin{figure}[t]
    \centering
    \includegraphics[width=\linewidth]{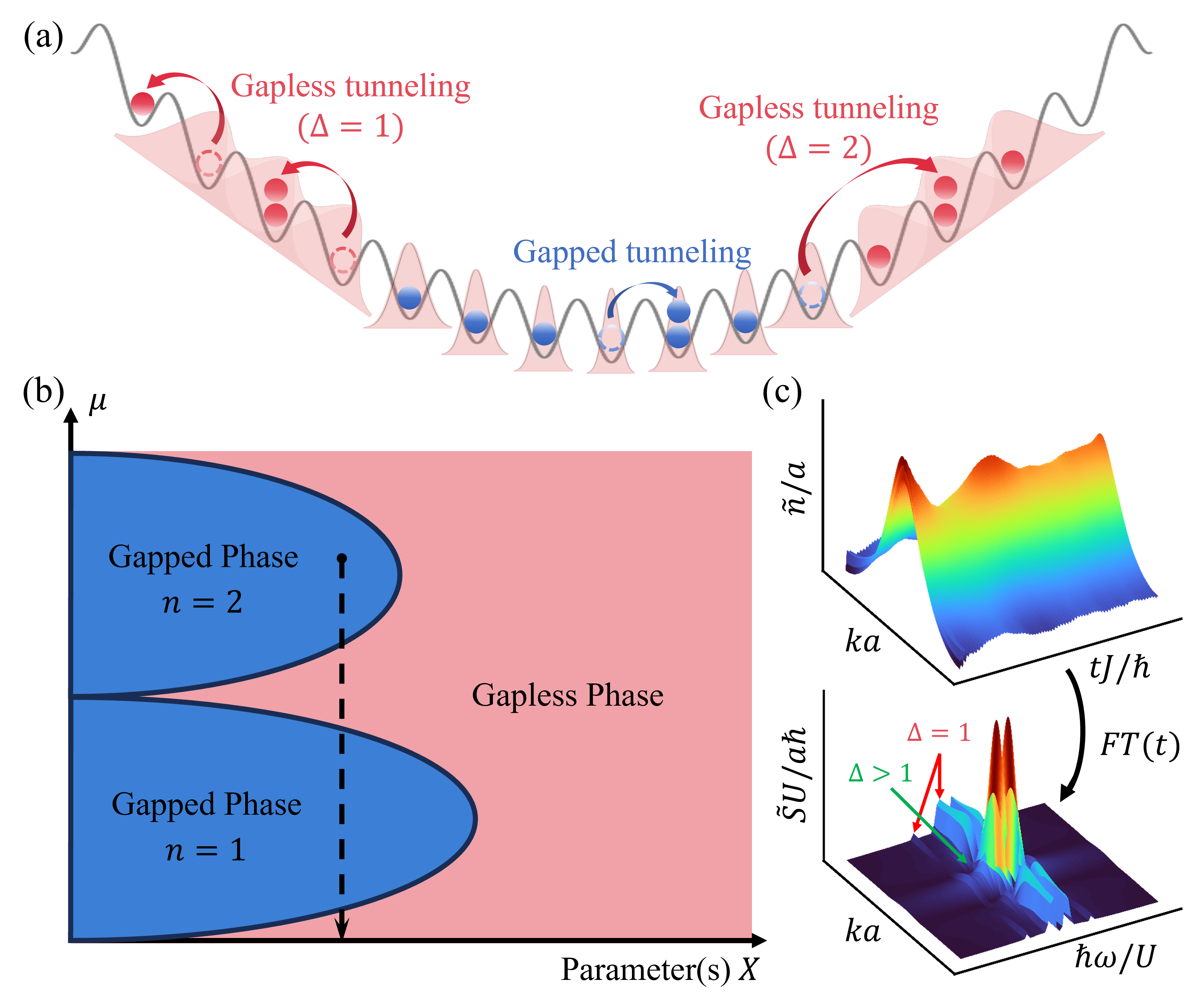}
    \caption{Principle of the tunneling-probe scheme.
    (a)~Schematic tunneling processes in a harmonically confined lattice with coexisting gapless (red) and gapped (blue) regions.
    Blue arrows illustrate gapped tunneling
    processes with a finite intrinsic particle-hole energy cost.
    Red arrows illustrate gapless tunneling processes, including
    representative separations $\Delta=1$ and $\Delta=2$.
    (b)~Schematic phase diagram of the corresponding uniform
    system. At a fixed control parameter $X$,
    the spatially varying effective chemical potential $\mu-V_{\rm ext}(i)$ scans the diagram along the dashed vertical line
    within the local density approximation.
    (c)~Quench-spectroscopy protocol. A global quench is followed
    by time-resolved TOF measurements of $n(k,t)$. The resulting
    quench spectral function $S(k,\omega)$ encodes information
    about the energies and spatial locations
    of the contributing tunneling processes.}
    \label{fig:fig1}
\end{figure}

Consider a quantum lattice model in the presence of a harmonic trap, as realized in ultracold atoms experiments. 
A prominent example is the harmonically confined one-dimensional Bose-Hubbard model (BHM), illustrated in Fig.~\ref{fig:fig1}(a).
Its Hamiltonian is
\begin{align}
\label{Eq.8}
\hat H={}&-J\sum_i\left(\hat a_i^\dagger\hat a_{i+1}+\mathrm{H.c.}\right)
+\frac{U}{2}\sum_i\hat n_i(\hat n_i-1)
\nonumber\\
&-\sum_i[\mu-V_{\rm ext}(i)]\hat n_i,
\end{align}
where $\hat a_i^{\dagger}$ and $\hat a_i$ are, respectively, the creation and annihilation operators of a boson at site $i$ and $\hat n_i=\hat a_i^{\dagger}\hat a_i$ is the local number operator. Here, $J$ is the nearest-neighbor tunneling amplitude, $U$ the on-site interaction, $\mu$ the chemical potential, and $V_{\rm ext}(i)=\alpha i^2/2$ the harmonic confinement, with $\alpha$ a constant. Site coordinates are measured in units of the lattice spacing $a$.
The schematic phase diagram in the absence of confinement ($\alpha=0$) is shown in Fig.~\ref{fig:fig1}(b), where $X$ generally represents a coupling parameter, here the tunneling $J$.
In the presence of confinement and within the local density approximation (LDA), the quantity $\mu(i)=\mu-V_{\rm ext}(i)$ acts as spatially varying chemical potential and scans the phase diagram along a vertical trajectory at fixed parameter $X$ (dashed line).
Gapless superfluid (SF) regions (red)
can then coexist with gapped Mott-insulator (MI) plateaus (blue) with integer filling.
These distinct regions support tunneling channels with different intrinsic energy costs, as illustrated in Fig.~\ref{fig:fig1}(a).
In this system, particle jumps between nearest-neigbouring sites are induced by first-order tunneling processes ($\Delta=1$) while longer distance jumps are induced by higher-order tunneling processes ($\Delta>1$).
Similar construction applies to other models with spatially coexisting gapless and gapped excitations, including the Fermi-Hubbard (FHM) system, discussed below, as well as anyon-Hubbard model, and spin models, for instance.

Elementary particle-hole excitation processes are induces by transferring a particle from site $i$ to site $j$ with an energy approximated by
\begin{equation}\label{eq:general_encoding}
E(x,\Delta) = E_{ph}+\alpha\Delta x,
\end{equation}
where $E_{ph}$ is the intrinsic particle-hole excitation energy in the absence of a trap,
$\alpha\Delta x = V_{\rm ext}(j)-V_{\rm ext}(i)$ is the potential energy difference between the site $i$ where a hole is created and the site $j$ where the particle is created, with $x=(i+j)/2$ the mid-point.
For the low-energy gapless channels, $E_{ph}\simeq0$ while for particle-hole excitations within MI gap,
$E_{ph}\simeq U$.
Instead, both processes encode their midpoint through the same potential-energy difference.
For a channel with identified separation and known intrinsic particle-hole cost, the excitation energy therefore determines its midpoint $x$.

In order to reveal this elementary processes, consider a quench-spectroscopy protocol~\cite{villa2019}. It consists in quenching one parameter of the Hamiltonian~(\ref{Eq.8}) and observe the subsequent dynamics of the system. The time-dependent momentum distribution $n(k,t)$ is measured via TOF imaging at various times.
It is linked to the one-body correlation function $G_{ij}(t)=\langle\hat a_i^\dagger(t)\hat a_j(t)\rangle$ by spatial Fourier transform, which writes
\begin{align}
\label{eq:momentum_distribution}
n(k,t)=\sum_{i,j}e^{ika(i-j)}G_{ij}(t).
\end{align}
For a pair of sites with $j-i=\Delta>0$ and separation $d=a\Delta$, the combined contribution of $G_{ij}(t)$ and $G_{ji}(t)=G_{ij}^*(t)$ to the momentum distribution is $n_{ij}(k,t)\equiv2\,\mathrm{Re}[e^{-ikd}G_{ij}(t)]$, or
\begin{align}
\label{eq:pair_momentum}
n_{ij}(k,t)
=2\,\mathrm{Re}\,G_{ij}(t)\cos(kd)
+2\,\mathrm{Im}\,G_{ij}(t)\sin(kd).
\end{align}
For the inversion-symmetric states and symmetry-preserving processes considered here, the sine terms corresponding to reflection-related pairs cancel each other,
and we find
\begin{align}
\label{eq:momentum_harmonics}
n(k,t)=N+2\sum_{\Delta\geq1}
C_\Delta(t)\cos(ka\Delta),
\end{align}
where $N$ is the conserved total particle number and $C_\Delta(t)=\sum_iG_{i,i+\Delta}(t)$ is real valued.
A particle-hole channel spanning $\Delta a$ therefore contributes to the momentum harmonic $\cos(ka\Delta)$.
On the other hand, information about the corresponding transfer energies $E(x,\Delta)$ is encoded in the frequency harmonics of $C_\Delta(t)$. They are revealed through
the quench spectral function (QSF), defined by the temporal Fourier transform $S(k,\omega)=\mathcal F_t\{n(k,t)-\overline{n(k)}\}$~\cite{villa2019}. Using the momentum-harmonic decomposition, we obtain
\begin{align}
S(k,\omega)
&=2\sum_{\Delta\geq1}\cos(ka\Delta)
\mathcal F_t\{C_\Delta(t)-\overline{C_\Delta}\}
\nonumber\\
\label{eq:qsf_harmonics}
&=2\sum_{\Delta\geq1}\cos(ka\Delta)
\sum_\nu A_{\Delta,\nu}\,
\delta(\omega-\omega_{\Delta,\nu}),
\end{align}
where $\nu$ labels the spectral branches, with frequencies $\omega_{\Delta,\nu}$ and amplitudes $A_{\Delta,\nu}$, and the overline denotes temporal averaging over the observation window.
The leading frequencies of $F_t\{C_\Delta(t)-\overline{C_\Delta}\}$ resolve the excitation energies $\omega_{\Delta,\nu}$, which are mapped onto locations via Eq.~\eqref{eq:general_encoding},
while the momentum harmonics distinguish transfer distances $\Delta$.
The observable contributions are selected by the initial state, quench, and measured correlation function.
We show below how to perform this task in Bose and Fermi models.


\section{Bose-Hubbard model}
\label{sec.BHM}
Consider first the BHM of Eq.~(\ref{Eq.8}).
Numerically, we obtain initial ground states using DMRG~\cite{white1992,schollwock2011} and simulate the dynamics using TEBD, as implemented in TeNPy~\cite{tenpy2024}. The calculations use $151$ lattice sites with open boundary conditions and $N=43$ particles. The tunneling amplitude $J$ and on-site interaction $U$ are determined from the lattice depth $V_x$ in units of the recoil energy $E_r$ at the fixed scattering length $a_s=100.4a_0$, corresponding to $^{87}$Rb, where $a_0$ is the Bohr radius. The parameter conversion and numerical details are given in Appendix~\ref{app:numerical}. For the lowest-order responses, we quench the lattice depth, thereby changing both $J$ and $U$ while keeping the trap strength $\alpha$ fixed. To resolve higher-order tunneling, we instead quench $\alpha$ at fixed lattice depth, as detailed below.
The momentum distribution is sampled at $N_t$ times over an observation time $t_e$.

\subsection{Lowest-order tunneling}
\label{sec:lowest_order_tunneling}

First-order tunneling processes, inducing nearest-neighbor ($\Delta=1$) jumps usually dominate the dynamics.
Here we prepare the system with the initial value $\alpha=\alpha_0=0.004E_r$, where $E_r$ is the recoil energy, and
suddenly quench the lattice depth by $2E_r$, considering both deeper-lattice (forward) and shallower-lattice (backward) quenches.
Equation~\eqref{eq:general_encoding} describes both the SF contribution at low energy and the MI contribution near $U$.
Both types of channels share the momentum harmonic $\cos(ka)$ but differ in their intrinsic particle-hole energy.

\subsubsection{Gapless channels}
\label{sec:gapless_tunneling}
For gapless channels, $E_{ph}\simeq0$, and the excitation energy, Eq.~\eqref{eq:general_encoding}, reduces to
\begin{align}
\label{Eq.3}
E(x,\Delta=1)=\alpha x.
\end{align}
Consider a gapless region containing $L$ sites,
$j,\ldots,j+L-1$, with center $s_{\rm mid}\equiv x=j+(L-1)/2$.
At its interfaces with neighboring insulating regions, the relevant particle-removal or particle-addition cost also vanishes in the local-density picture. Choosing the transfer orientation accordingly, the boundary sites
$j-1$ and $j+L$
therefore participate in the low-energy response. Neglecting residual boundary costs in the finite system, the nearest-neighbor channels start at
$i=j-1,\ldots,j+L-1$.
Their $L+1$ contributions form a band of energies equally spaced by $\delta E_1 = \alpha$, with center and width given by
\begin{align}
\label{Eq.6}
\overline E=E_c^{(1)}\simeq\alpha s_{\mathrm{mid}}
\quad ,
\quad
W_1=E_{\max}^{(1)}-E_{\min}^{(1)}\simeq\alpha L,
\end{align}
respectively.
We describe a fixed orientation on one side of the trap, and the reflection-related contributions are treated analogously. The energy center and width thus encode the center and extent of the region supporting these channels.

\begin{figure*}[t]
    \centering
    \includegraphics[width=0.9\linewidth]{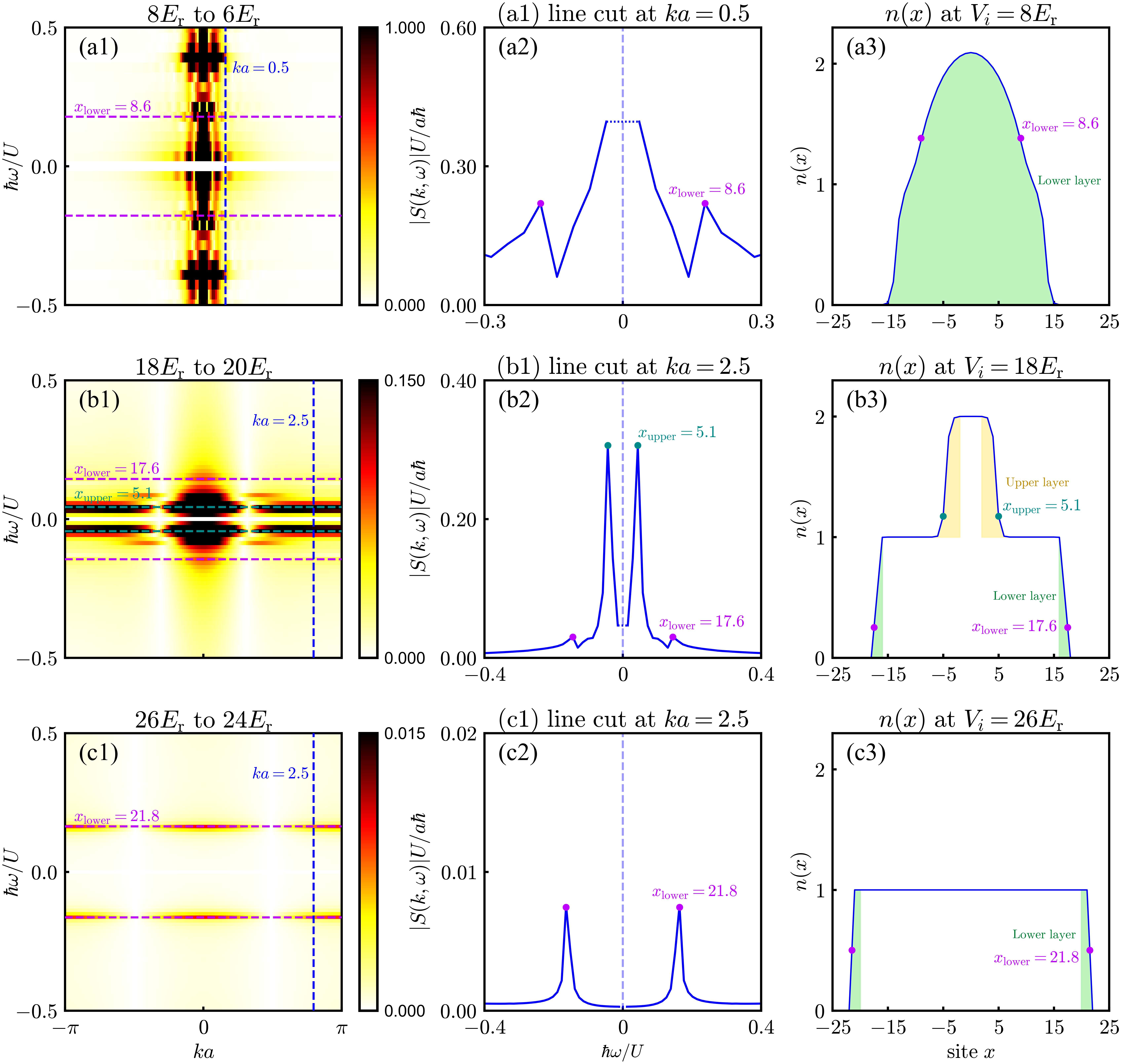}
    \caption{
    Lowest-order gapless tunneling in the confined
    Bose-Hubbard model.
    (a1)-(c1) Quench spectral functions obtained from
    DMRG ground states and TEBD time-dependent dynamics.
    (a2)-(c2) Corresponding line cuts at momenta chosen to isolate the tunneling features with appreciable spectral weight, as indicated by the vertical blue dashed lines in the corresponding panels (a1)-(c1).
    (a3)-(c3) Initial density profiles obtained from equilibrium DMRG calculations.
    The initial configurations range from a
    predominantly SF cloud in (a), through a
    multilayer wedding-cake structure in (b), to
    a cloud with a central MI region in (c).
    Green shading marks the connected SF cloud
    in (a3) and the lower SF regions ($0<n<1$)
    in (b3), (c3); yellow shading marks the
    upper SF regions ($1<n<2$) in (b3).
    The corresponding spectral features and
    inferred positions are marked in purple
    and cyan, respectively.
    Positions obtained from the low-energy peak
    energies using Eq.~\eqref{Eq.6} agree with the
    corresponding SF regions, supporting their
    interpretation as gapless tunneling excitations.}
    \label{fig:fig2}
\end{figure*}

Figure~\ref{fig:fig2} compares the response for
(a)~a predominantly SF cloud,
(b)~a multilayer wedding-cake configuration, and
(c)~a cloud with a central MI region.
Throughout the following figures, spectra and line cuts show $|S(k,\omega)|$, and the zero-frequency component is omitted~\cite{velocityhierarchy}. For the predominantly SF cloud in Fig.~\ref{fig:fig2}(a2), we choose $ka=0.5$ because the spectral weight is concentrated at low momenta, making the tunneling peaks more visible. For the configurations in Figs.~\ref{fig:fig2}(b2) and (c2), we instead use $ka=2.5$ to distinguish the tunneling features from the central small-momentum response. Both choices avoid the node at $ka=\pi/2$ where the $\Delta=1$ harmonic vanishes, see~\eqref{eq:qsf_harmonics}.

Although theory predicts a group of branches at slightly different energy inside each gapless region, their distinguishability depends on both the
finite observation time and the widths of the
individual spectral peaks.
In the spectra considered here, the characteristic
Fourier resolution $2\pi\hbar/t_e$ exceeds
the branch spacing.
Moreover, the individual peak widths, characterized
by their full width at half maximum $D_E$,
can also exceed $\delta E$, causing neighboring
contributions to overlap.
These widths include any broadening arising
from the finite observation time. The branches are therefore unresolved and form a dominant feature for each identified SF region. Its maximum estimates $E_c^{(1)}$ when the weights and broadening produce an approximately symmetric single peak, and the spectral width provides an estimate of the spatial extent $W_1/\alpha$.

We then identify the peak energies and convert it into the position of the corresponding gapless region through Eq.~\eqref{Eq.6}.
This yields the positions of the SF layers: lower layer at $x_{\textrm{\tiny lower}}$ and, if it exists, upper layer at $x_{\textrm{\tiny upper}}$, see Figs.~\ref{fig:fig2}(a2), (b2), and (c2).
These inferred positions are indicated onto the independently computed density profiles in Figs.~\ref{fig:fig2}(a3), (b3), and (c3).
As expected, they
lie within the connected SF cloud in Fig.~\ref{fig:fig2}(a3), the lower SF layer with density $0<n<1$ in Figs.~\ref{fig:fig2}(b3) and (c3), and the upper SF layer with density $1<n<2$ in Fig.~\ref{fig:fig2}(b3).
The observed low-energy features therefore occur
at energies consistent with tunneling in the
regions supporting gapless density excitations.
This correspondence identifies their spatial
origin and supports their interpretation as
unresolved groups of lowest-order tunneling branches.

\begin{figure}[t]
    \centering
    \includegraphics[width=\linewidth]{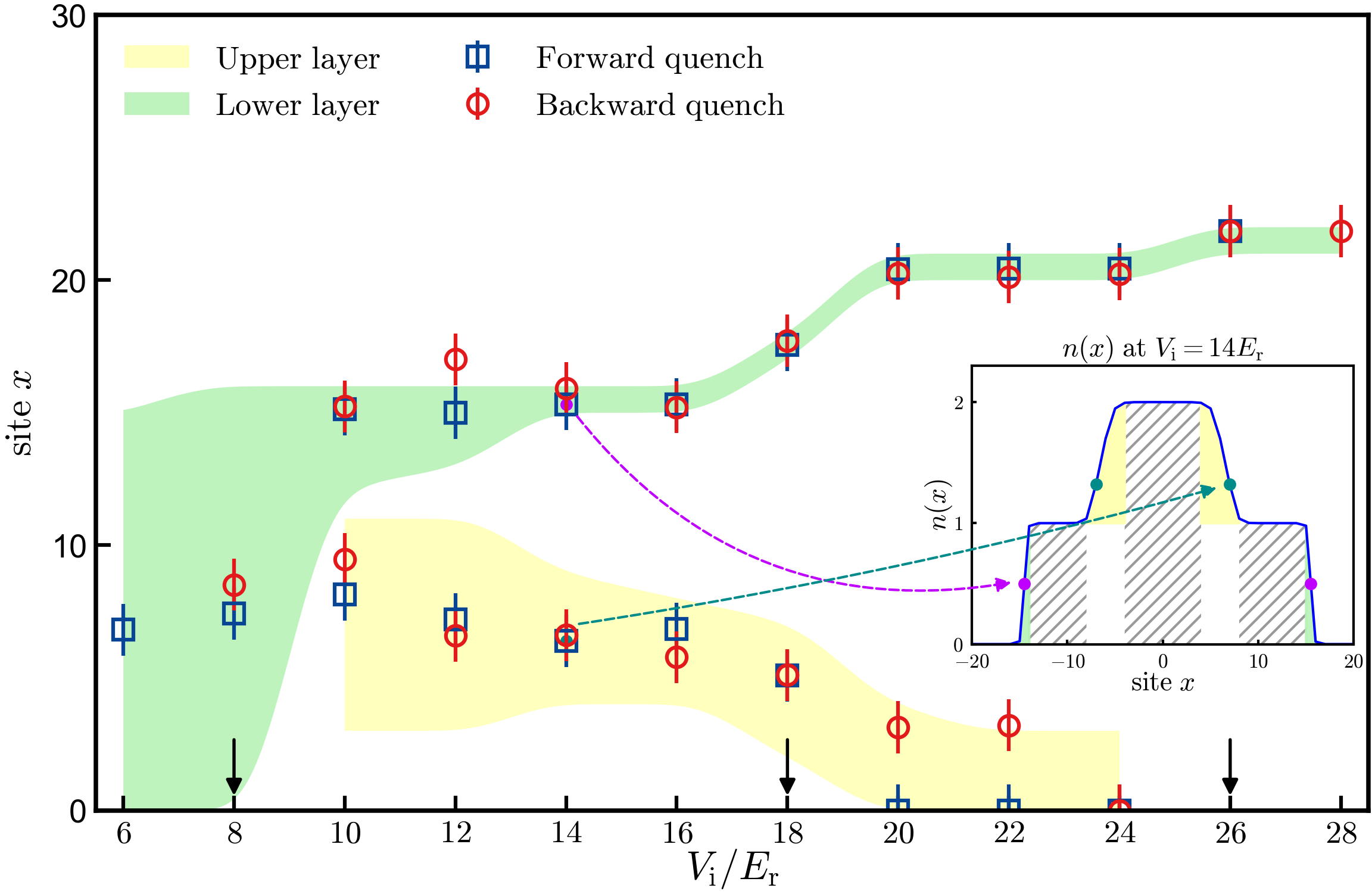}
    \caption{Gapless tunneling signatures across initial lattice depths $V_i$. Peak energies from QSF cuts at $ka=2.5$ are mapped to positions using Eq.~\eqref{Eq.6}. Blue and red symbols correspond to forward and backward quenches, respectively; error bars represent the spatial uncertainty associated with finite spectral resolution. Green and yellow shading indicate the lower and upper SF layers of the initial states from equilibrium DMRG calculations. The positions inferred from tunneling-probe spectroscopy are consistent with these regions over the investigated range. Black arrows mark the initial lattice depths $V_i=8E_r$, $18E_r$, and $26E_r$ corresponding to the three configurations in Fig.~\ref{fig:fig2}. The inset shows the initial density profile at $V_i=14E_r$, with gray hatching marking the MI regions. Purple and cyan points indicate the inferred lower- and upper-layer positions, respectively, with dashed arrows linking them to the corresponding points in the main panel.}
    \label{fig:fig3}
\end{figure}

We further test this scheme over a wide range of initial lattice depths $V_x=V_i$. The results shown in Fig.~\ref{fig:fig3} confirm that the positions inferred from the low-energy peaks of the QSF lie within the corresponding lower (green) and upper (yellow) SF regions. Here, we extract the characteristic center positions of the SF regions, while the spatial extent of the MI regions, marked by gray hatching in the inset, will be inferred from the gapped tunneling response. As the spatial arrangement of the SF regions changes, the characteristic excitation energies follow the predicted correspondence. In addition, the positions inferred from forward (blue squares) and backward (red circles) quenches agree, within the uncertainty associated with the finite spectral resolution, as expected for a weak-amplitude quench. This agreement supports a common tunneling interpretation of the low-energy response across the investigated configurations.

\subsubsection{Gapped channels}
\label{sec:gapped_tunneling}
For gapped channels within a strong-coupling MI plateau, the energy-position relation, Eq.~(\ref{eq:general_encoding}), applies with the additional energy shift $E_{ph}\simeq U$.
Moreover, the two nearest-neighbor transfer directions contribute at $U\pm\alpha x$, yielding a symmetric response around $U$~\cite{yu2025}. 
\begin{align}
\label{Eq.3gapped}
E(x,\Delta=1) = U \pm \alpha x.
\end{align}
Hence, for a MI plateau extending radially from $x_1^m$ to $x_1^M$, the boundary-associated energies are $U\pm\alpha x_1^m$ and $U\pm\alpha x_1^M$.

\begin{figure*}[t]
    \centering
    \includegraphics[width=0.9\linewidth]{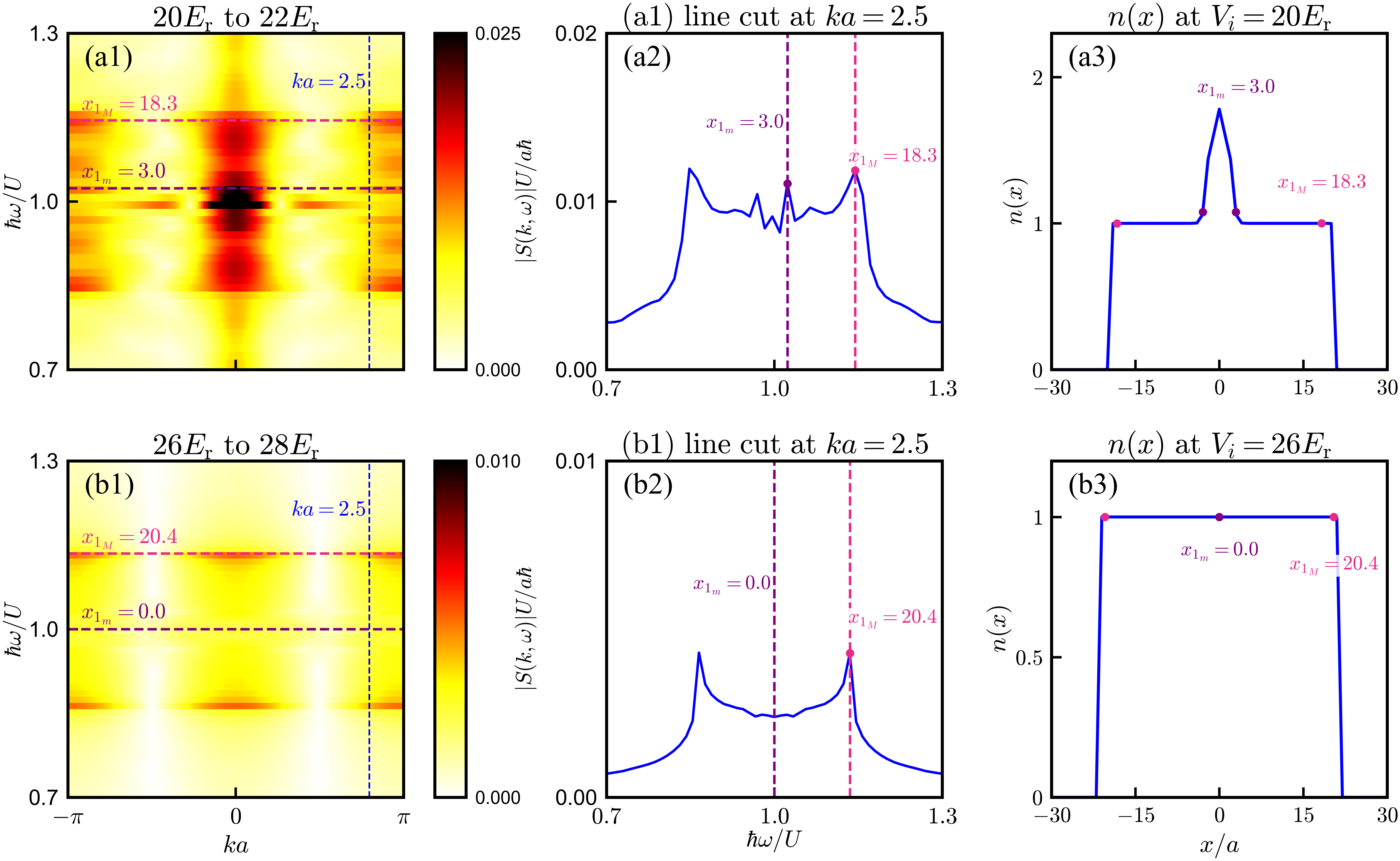}
    \caption{Lowest-order gapped tunneling in the confined Bose-Hubbard model.
    (a1), (b1) QSFs for two initial configurations containing MI regions, with corresponding line cuts at $ka=2.5$ (dashed blue lines) in (a2), (b2) and initial density profiles in (a3), (b3).
    All spectra are symmetrized about $\hbar\omega=U$.
    Purple and pink dashed lines in the spectra mark the characteristic energies used to infer the inner ($x_1^m$) and outer ($x_1^M$) boundaries of the MI region through the gapped tunneling relation.
    The inferred positions are marked by dots in the density profiles.
    Only the $\hbar\omega>U$ side of the spectra is annotated.
    In (a), the MI region surrounds an SF center, and two boundary-related peaks are resolved.
    In (b), the MI region extends to the trap center, so $x_1^m=0$, and only the outer-boundary peak is resolved.
    }
    \label{fig:figgapped}
\end{figure*}

Fig.~\ref{fig:figgapped} tests this prediction for (a)~a MI region surrounding a SF center and (b)~a MI region extending to the trap center.
To improve the signal-to-noise ratio, the displayed spectral modulus is averaged with its symmetric about $\hbar\omega=U$:
\begin{align}
\label{eq:gapped_symmetrization}
S(k,\omega) \rightarrow \frac12\left[
|S(k,\omega)|+
\left|S\left(k,\frac{2U}{\hbar}-\omega\right)\right|
\right].
\end{align}
The cuts at $ka=2.5$ show enhanced response near the boundary-associated energies. When $x_1^m>0$, two peaks are resolved on the $\hbar\omega>U$ side; when $x_1^m=0$, only the outer-boundary peak remains. Their positions agree with the initial MI boundaries.
For instance, for a quench from $V_i=20\Er$ to $22\Er$, we find $x_1^m \simeq 3$ and $x_1^M \simeq 18$, see Fig.~\ref{fig:figgapped}(a);
For a quench from $V_i=26\Er$ to $28\Er$, we find $x_1^m=0$ and $x_1^M \simeq 20$, see Fig.~\ref{fig:figgapped}(b).
These values are consistent with the MI regions in initial density profiles at $V_i=20\Er$ and $V_i=26\Er$, see Fig.~\ref{fig:figgapped}(a3) and (b3).
The relative boundary enhancement is a feature of the finite-time calculated spectral response. 
The gapped response thus provides an estimate of the spatial extent of the MI regions, such as the hatched intervals illustrated in the inset of Fig.~\ref{fig:fig3}. Combined with the center positions extracted from the gapless response, these boundaries also constrain the intervening SF regions, providing the basis for the real-space reconstruction developed below.

\subsection{Higher-order tunneling}
\label{sec:higher_order}

We now consider higher-order gapless processes and test the separation dependence of both the energies and momentum harmonics.
In the previous calculations, such higher-order channels are dominated by the $\Delta=1$ channel.
To enhance their visibility, we prepare the initial state in a weak trap and then increase its curvature. Small initial detunnings favor longer-range correlations, while the larger final trap curvature separates their excitation energies. Specifically, at fixed $V_x=26E_r$,
we quench from $\alpha_i=0.02\alpha$ or $0.01\alpha$ to $\alpha_f=\alpha$,
with results shown in Figs.~\ref{fig:fig4}; further details of the trap-quench protocol are given in Appendix~\ref{SM.3}.
We observe rich spectral structures, which we interpret below.

\begin{figure*}[t]
    \centering
    \includegraphics[width=\linewidth]{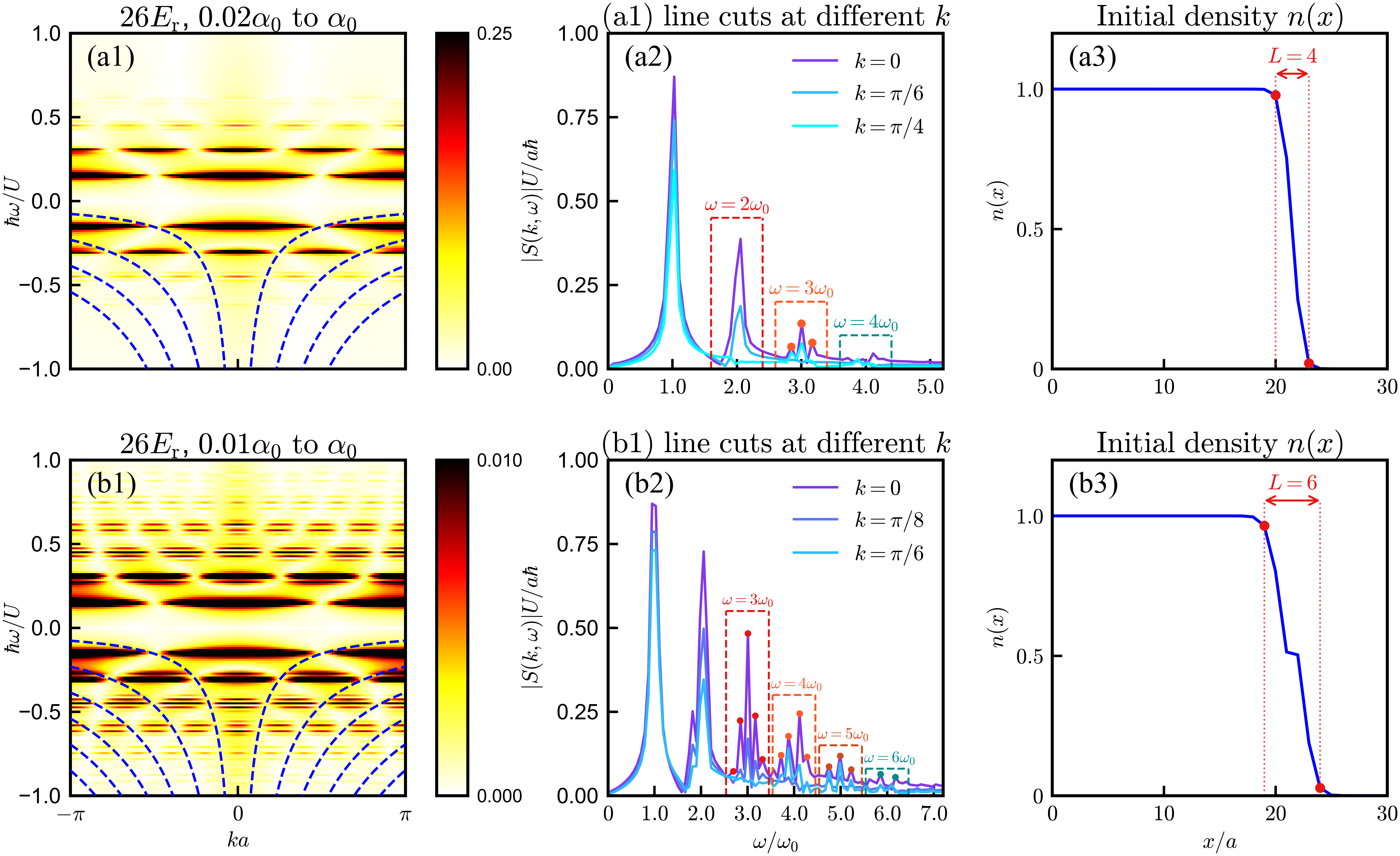}
    \caption{Higher-order tunneling signatures in the confined Bose-Hubbard model. Initial states are prepared at $V_x=26E_r$ with $\alpha_i=0.02\alpha_0$ in (a1)-(a3) and $\alpha_i=0.01\alpha_0$ in (b1)-(b3), followed by a trap quench to $\alpha_f=\alpha_0$. (a1), (b1) QSFs, with blue dashed curves indicating the predicted momentum nodes of different-order contributions evaluated at their characteristic excitation energies, as illustrated in Eq.~\eqref{eq:higher_order_node_curves}. (a2), (b2) Corresponding frequency spectra at the momenta specified in the legends. Colored boxes group the branches assigned to different tunneling orders. The branch spacing increases and the branch number decreases with increasing order. (a3), (b3) Initial density profiles on the right half of the trap, with red dots and dotted lines marking the endpoints of the SF region. The resolved branch counts and maximum gapless tunneling orders yield $L=4$ in (a) and $L=6$ in (b), consistent with the SF-region lengths indicated in the density profiles.}
    \label{fig:fig4}
\end{figure*}

For a channel spanning $\Delta$ sites, using the same participating boundary sites as above, the allowed starting sites are $i=j-1,\ldots,j+L-\Delta$ for $1\leq\Delta\leq L$,
with maximal order
\begin{equation}\label{eq:length_from_cutoff}
\Delta_{\max} = L.
\end{equation}
Each starting site produces a branch, which total number is
\begin{equation}\label{eq:length_from_branches}
D(\Delta) = L -\Delta+2,
\end{equation}
and inter-branch spacing $\delta E_\Delta=\alpha\Delta$.
The spectral edges are
\begin{align}
\label{eq:branch_edges}
E_{\min,\max}^{(\Delta)}\simeq\alpha\Delta\left[x\mp\frac{L-\Delta+1}{2}\right],
\end{align}
so that the band center and width are, respectively,
\begin{equation}\label{eq:branch_width}
E_c^{(\Delta)} \simeq\alpha\Delta x
\quad , \quad
W_\Delta \simeq\alpha\Delta(L-\Delta+1),
\end{equation}
hence generalizing Eq.~(\ref{Eq.6}) to $\Delta > 1$.
Thus, increasing $\Delta$ produces fewer and more widely separated branches.

In the first configuration, Fig.~\ref{fig:fig4}(a1), with cuts at various values of $k$ in Fig.~\ref{fig:fig4}(a2),
we find tunneling contributions up to $\Delta_{\max}=4$, with the highest-order feature being weak.
This yields a SF region size $L=4$, consistent with the $D(\Delta=3)=3$ peaks observed around $\omega=3\omega_0$; the other $D(\Delta)$ branches are not resolved here. The corresponding initial density profile, prepared at $\alpha_i=0.02\alpha_0$, is shown in Fig.~\ref{fig:fig4}(a3), where the marked SF endpoints independently confirm $L=4$.
In the second configuration, Figs.~\ref{fig:fig4}(b1)-(b2), we find tunneling contributions up to $\Delta_{\max}=6$,
$D(\Delta=3)=5$, $D(\Delta=4)=4$, $D(\Delta=5)=3$, and $D(\Delta=6)=2$, all giving the SF region size $L=6$.
These independent assignments agree with the initial configuration at $\alpha_i=0.01\alpha_0$, see Fig.~\ref{fig:fig4}(b3).

Moreover, the various momentum harmonics in Eq.~\eqref{eq:momentum_harmonics} produce nodes when the cosine function vanishes, i.e.~for
\begin{align}
\label{eq:higher_order_nodes}
ka=\frac{(2r-1)\pi}{2\Delta},
\end{align}
with integers $r$ chosen within the measured momentum range.
Defining
$\omega_0=\alpha x /\hbar$,
the order centers satisfy $\omega_c^{(\Delta)}=\Delta\omega_0$,
and the node positions lie on
\begin{align}
\label{eq:higher_order_node_curves}
\omega_c=\frac{(2r-1)\pi}{2ka}\omega_0.
\end{align}
As expected, these lines, shown as dashed blue lines in Figs.~\ref{fig:fig4}(a1) and (b1), pass through the spectral nodes,
hence in good agreement with the observed spectral structure.
Note that cuts at the harmonic nodes further help distinguish overlapping orders. For example, $ka=\pi/6$ suppresses $\Delta=3$, whereas $ka=\pi/8$ suppresses $\Delta=4$, which can help us identify the branch counts. The joint agreement of momentum nodes, energy spacings, branch counts, and sequence endpoints verifies the higher-order tunneling picture.

\section{Extensions of the models and applications}
\subsection{Fermi-Hubbard model}
\label{sec:fermionic_tunneling}

The tunneling-probe spectroscopy scheme demonstrated above can be extended
across particle statistics.
To show this, consider now the repulsive SU(2) Fermi-Hubbard model,
\begin{align}
\label{Eq.9}
\hat H={}&-J\sum_{i,\sigma=\uparrow,\downarrow}
\left(\hat c_{i,\sigma}^\dagger\hat c_{i+1,\sigma}+\mathrm{H.c.}\right)
+U\sum_i\hat n_{i\uparrow}\hat n_{i\downarrow}
\nonumber\\
&-\sum_i[\mu-V_{\rm ext}(i)]\hat n_i,
\end{align}
where $\hat c_{i,\sigma}^{\dagger}$ creates and $\hat c_{i,\sigma}$ annihilates a fermion with spin $\sigma=\uparrow,\downarrow$ at site $i$,
$\hat n_{i,\sigma}=\hat c_{i,\sigma}^{\dagger}\hat c_{i,\sigma}$ is the number of fermions with spin $\sigma$ in site $i$, and $\hat n_i=\hat n_{i,\uparrow}+\hat n_{i,\downarrow}$ their sum.
Here, $J$ is the nearest-neighbor tunneling amplitude, $U>0$ the on-site repulsion between opposite-spin fermions, $\mu$ the chemical potential, and $V_{\rm ext}(i)=\alpha i^2/2$ the harmonic confinement. The model supports metallic regions at $0<n<1$ and $1<n<2$, a MI at $n=1$, and a band insulator at $n=2$, while $n=0$ corresponds to the vacuum.
The model is characterized by spin-charge separation.
The density (charge) excitations, which involve redistribution of the total local occupation, are gapless in metallic phases and gapped in insulating pahases. In contrast, the spin excitations are always gapless. In particular, the one-dimensional Mott-insulating phase has a charge gap while its spin excitations remain gapless~\cite{essler2005}.

\begin{figure*}[t]
    \centering
    \includegraphics[width=0.9\linewidth]{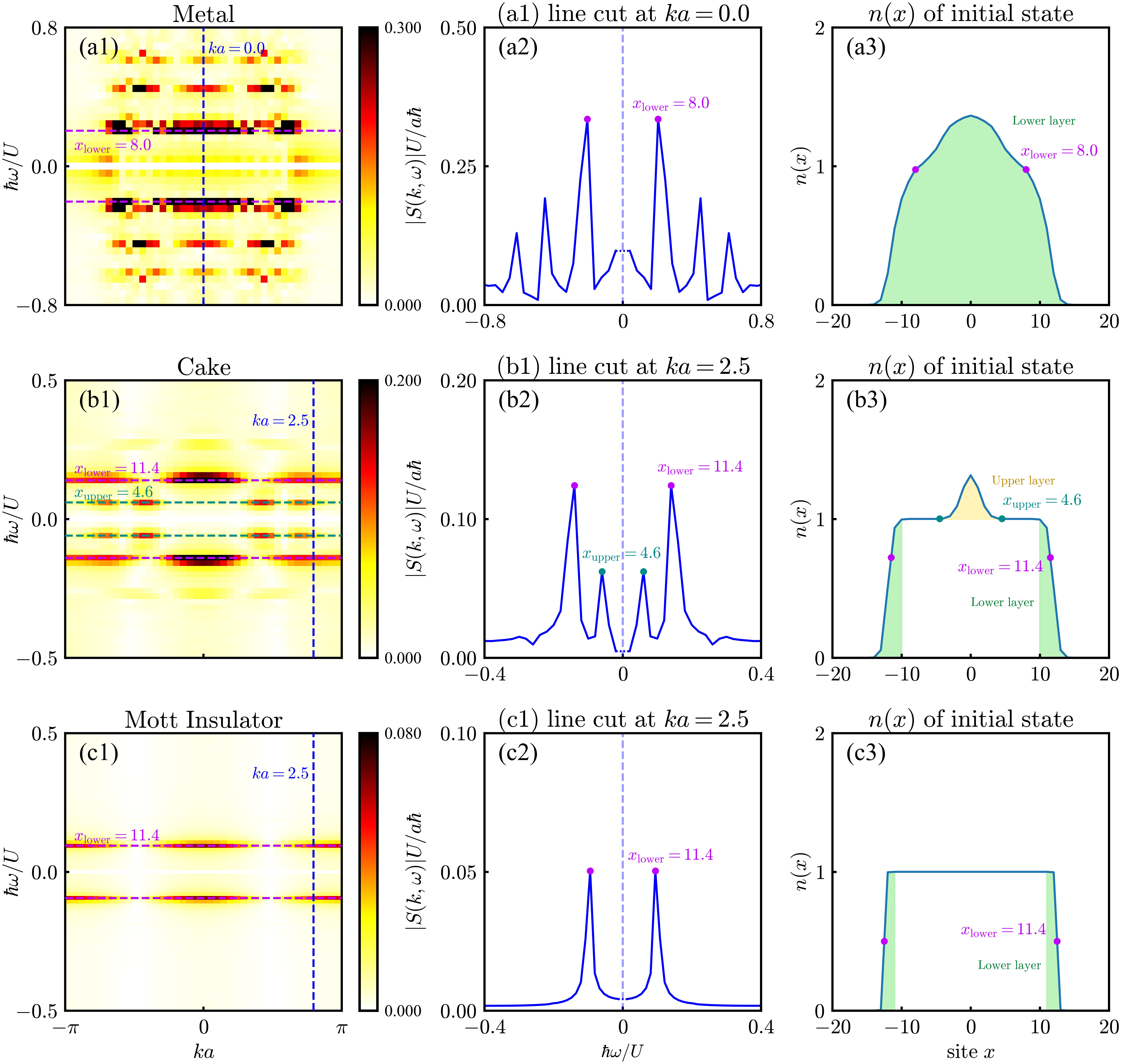}
    \caption{
    Probing tunneling processes in the
    SU(2) Fermi-Hubbard model.
    Representative QSFs obtained from
    DMRG ground states and TEBD dynamics
    are shown for three initial
    configurations:
    (a1) predominantly metallic,
    (b1) wedding-cake, and
    (c1) with a central MI region.
    The corresponding QSF line cuts are displayed in (a2)-(c2).
    Panels (a3)-(c3) show the initial density profiles.
    Higher-order tunneling features
    are also visible in (a1) and (a2).
    Green shading marks the connected
    metallic cloud in (a3) and the
    lower metallic regions in (b3)
    and (c3); yellow shading marks
    the upper metallic region in (b3).
    The corresponding spectral markers
    are purple and cyan, respectively.
    }
    \label{fig:figS5}
\end{figure*}

Using the same DMRG and TEBD methods as above,
we investigate the tunneling response for
three representative initial configurations, with results shown in Fig.~\ref{fig:figS5}:
(a)~a predominantly metallic cloud,
(b)~a wedding-cake structure, and
(c)~a cloud with a central MI region.
The calculations use $41$ lattice sites and $N=25$ particles, with $N_\uparrow=13$ and $N_\downarrow=12$, giving the smallest population imbalance compatible with an odd total particle number. Both component particle numbers are conserved quantities during the evolution, fixing the total spin projection to $S^z_{\textrm{tot}}=(N_\uparrow-N_\downarrow)/2=1/2$.
The dynamics are induced by suddenly changing the lattice depth by $2\Er$, and the quench changes both $J$ and $U$ according to the same single-band lattice-depth parametrization used for the BHM.
We analyze the spin-summed momentum
distribution,
$n(k,t)=n_\uparrow(k,t)+n_\downarrow(k,t)$,
and obtain its QSF using the same temporal
Fourier analysis as above.
Our analysis focuses on the tunneling
features associated with density
redistribution.

We identify the contributing tunneling processes by combining their excitation energies with their momentum dependence. As established above, lowest-order processes originating from different spatial regions share the geometric harmonic $\cos(ka)$ but can occur at different energies, whereas higher-order processes contribute harmonics $\cos(ka\Delta)$ with additional momentum nodes. Once the tunneling order is assigned, the gapless relation $\hbar\omega=\alpha\Delta x$ maps the excitation energy to its spatial origin.

The configuration with a central MI region provides the simplest example. In Figs.~\ref{fig:figS5}(c1) and (c2), a single dominant positive-frequency feature is assigned to lowest-order tunneling in the surrounding metallic regions. The cut is taken at $ka=2.5$, following the same choice as in the BHM analysis. Its peak energy corresponds to $x_{\mathrm{lower}}\simeq11.4$, consistent with the metallic wings in Fig.~\ref{fig:figS5}(c3). For the wedding-cake configuration, two distinct positive-frequency peaks are resolved in the cut at $ka=2.5$ shown in Fig.~\ref{fig:figS5}(b2). Their assignment to lowest-order processes yields $x_{\mathrm{upper}}\simeq4.6$ for the lower-energy peak and $x_{\mathrm{lower}}\simeq11.4$ for the higher-energy peak. These positions agree with the inner ($1<n<2$) and outer ($0<n<1$) metallic regions in Fig.~\ref{fig:figS5}(b3), respectively. 

The predominantly metallic configuration in Figs.~\ref{fig:figS5}(a1) and (a2) exhibits additional higher-energy features. Here, the cut is taken at $ka=0$, where all harmonics $\cos(ka\Delta)$ equal unity, so no tunneling order is suppressed by a momentum node there. The dominant lowest-order peak gives $x\simeq8.0$ within the connected metallic cloud shown in Fig.~\ref{fig:figS5}(a3). The higher-energy features exhibit additional momentum oscillations in the two-dimensional QSF shown in Fig.~\ref{fig:figS5}(a1), supporting their interpretation as higher-order tunneling contributions. For a contribution of order $\Delta$, the predicted nodes occur at $ka=(2r-1)\pi/(2\Delta)$: for example, $\Delta=2$ gives nodes at $ka=\pi/4$ and $3\pi/4$, while $\Delta=3$ gives nodes at $ka=\pi/6$, $\pi/2$, and $5\pi/6$ within $0<ka<\pi$. Similarly as discussed in Sec.~\ref{sec:higher_order}, these order-dependent momentum structures, together with the characteristic excitation energies, distinguish higher-order transfer from lowest-order processes originating from different regions. The initial density profiles provide an independent spatial reference for testing the resulting assignments.

\subsection{Visualization scheme of phase landscapes}
\label{sec:reconstruction}
\begin{figure}
    \centering
    \includegraphics[width=\linewidth]{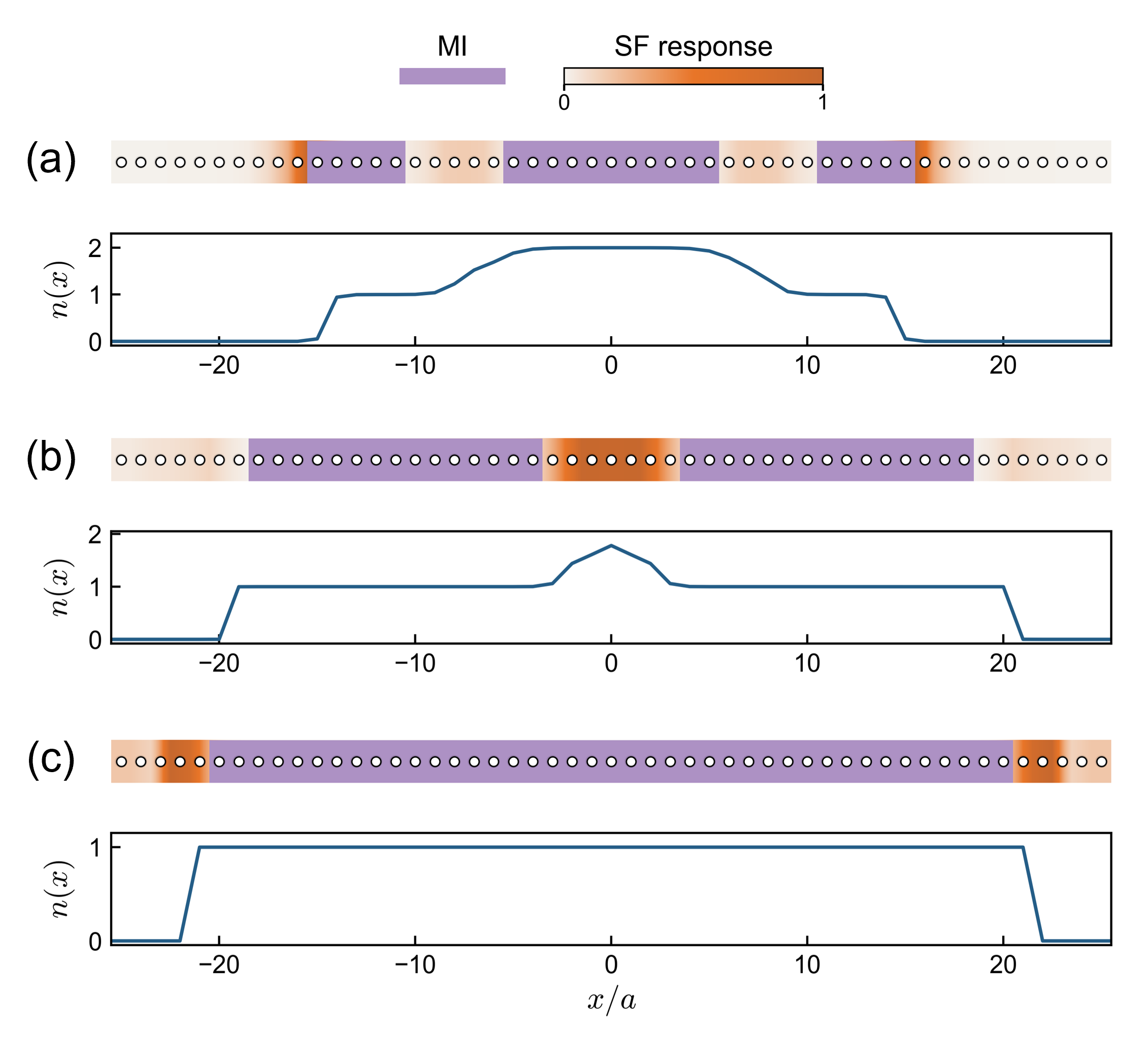}
    \caption{
    Schematic real-space reconstruction of phase landscape from tunneling-probe spectroscopy. The initial configurations contain (a) a two-layer wedding-cake structure with an MI center, (b) a two-layer structure with an SF center, and (c) a one-layer structure with an MI center. In each panel, the upper strip combines the spatial envelope inferred from the low-energy tunneling response (orange shading) with MI intervals inferred from the gapped response (purple bands). White circles with black outlines indicate lattice sites. The orange color scale represents the normalized gapless response, while the purple bands identify MI regions without encoding their filling. The lower curve shows the initial density profile $n(x)$ obtained from equilibrium DMRG, providing an independent reference for the inferred spatial structure. The upper strip is a schematic visualization of tunneling information, not a quantitative reconstruction of the local density.
    }
    \label{fig:fignx}
\end{figure}

The bosonic and fermionic results above demonstrate that tunneling spectra encode the spatial organization of coexisting phases across different models and particle statistics. The lowest-order gapless and gapped responses provide complementary spatial information, while higher-order features further constrain the extent of the regions supporting tunneling.
Here, we show that information extracted from the lowest-order responses can be leveraged to produce a heuristic real-space reconstruction of the phase landscape. Figure~\ref{fig:fignx} shows the resulting one-dimensional schematics for three representative initial configurations: orange shading represents the gapless tunneling response, purple bands mark the inferred MI intervals, and circles indicate lattice sites. The corresponding initial density profiles $n(x)$ obtained from DMRG are shown below as an independent spatial reference.
To obtain these results, we use momentum cuts of the QSF in which the
relevant tunneling features can be identified
and separate the low-energy response from the
gapped response near $U$. At a selected momentum $k_0$, we use the spectral intensity $|S(k_0,\omega)|$
as the input to the reconstruction.
The reconstruction then proceeds in three steps:
(i)~mapping the gapless spectral weight to position (see Sec.~\ref{sec:lowest_order_tunneling}),
(ii)~identifying the gapped regions (see Sec.~\ref{sec:gapped_tunneling}),
and (iii)~combining these results into a schematic lattice representation.
The complete algorithm and implementation details are given in Appendix~\ref{app:reconstruction}.

For the gapless contribution, the lowest-order gapless energy-position relation, $\omega=\alpha x$,
maps the selected low-energy spectral intensity onto a spatial weight,
$W(x)=|S(k_0,\alpha x)|$,
where $x$ is the tunneling midpoint coordinate
in units of the lattice spacing and $\alpha$
is the final trap curvature.
For the reflection-symmetric configurations
considered here, the inferred profile is
mirrored about the trap center.
This mapping produces a spatial envelope of
the gapless tunneling response.
Its maxima identify the dominant contributing
regions, while its width provides an approximate
indication of their extent.
The envelope retains the effects of relative
spectral weights and finite observation time, and
its amplitude therefore represents the measured
response rather than the local occupation.
As a result, the reconstruction can remain
informative even when the individual
lowest-order branches are unresolved.

For the gapped contribution, we analyze the
response near the characteristic particle-hole gap
energy $U$. Following the analysis above, we
symmetrize this part of the spectrum about
$\omega=U$ and identify the features associated
with the MI boundaries. 
Their energy offsets from $U$ are converted into spatial positions using the gapped tunneling relation, $\omega=U+\alpha x$. These positions delimit the candidate MI intervals, which are displayed as uniformly colored bands. The central-region classification, the assumed wedding-cake ordering, and the peak-selection rules used to identify these intervals are specified in Appendix~\ref{app:reconstruction}.

Comparison with the independently calculated density profiles in Fig.~\ref{fig:fignx} shows that the reconstruction captures the principal spatial arrangement of the SF and MI regions, including the character of the trap center and the surrounding layered structure. These examples demonstrate that the lowest-order gapless and gapped responses already provide sufficient information to reconstruct the main features of the phase landscape. By linking excitation energies to the regions supporting the corresponding tunneling processes, the scheme translates global quench spectra into an intuitive real-space representation of coexisting quantum phases.

\subsection{Experimental implementation and resolution}
In our tunneling microscope scheme, energy measurements are leveraged to determine positions. Hence, spatial resolution
requires sufficient observation time to resolve the relevant spectral features and a sufficiently short sampling interval to cover their excitation frequencies without aliasing.
The energy-position relation \eqref{eq:general_encoding}
converts spectral resolution $\delta E_{\mathrm{res}}$ into spatial resolution, using
$\delta x \sim {\delta E_{\mathrm{res}}}/{|\partial_x E(x,\Delta)|}$.
When $E_{ph}$ is approximately position independent, a finite observation time $t_e$
yields $\delta E_{\mathrm{res}} = 2\pi\hbar/t_e$
and the characteristic Fourier-limited estimate
\begin{align}
\label{eq:time_spatial_resolution}
\delta x
\sim
\frac{2\pi\hbar}{\alpha|\Delta|t_e}.
\end{align}
where $x$ is measured in units of the lattice spacing.

To achieve single-site spatial resolution, we quantify these requirements for lowest- and higher-order tunneling processes and give a concrete implementation using one-dimensional gases of $^{87}\mathrm{Rb}$~\cite{yu2025,cheneau2012,zhao2025dissipative,tian2026dimensional}.
We consider a Bose-Einstein condensate of $^{87}\rm Rb$ prepared in the $\ket{F=1,m_F=1}$ state with the s-wave scattering length $a_s=100.4\,a_0$.
Deep optical lattices are applied in the transverse $y-z$ plane to form an array of one-dimensional tubes, with an average atom number per tube $N=43$.
Along the one-dimensional direction, we assume an optical lattice created by a laser with wavelength $\lambda=1064\,\rm nm$, corresponding to a lattice spacing $a=\lambda/2=532\,\mathrm{nm}$ and recoil energy $E_r=1.344\times10^{-30}\,\mathrm{J}$. 
The reference harmonic confinement used in our calculations corresponds to $\omega_{\mathrm{1D}}=2\pi\times57.9\,\mathrm{Hz}$, with $\alpha_0=m\omega_{\mathrm{1D}}^2a^2\simeq0.004E_r$.

Note that the integer separations considered above arise from the single-orbital lattice geometry. In a lattice with multiple localized orbitals per unit cell, such as a double-well superlattice, tunneling can connect two orbitals separated by $d<a$, where $a$ is the unit-cell period. For such a channel, the same encoding applies with $\Delta=d/a$ and momentum harmonic $\cos(kd)$, provided that its intrinsic excitation energy is identifiable. Thus, the encoding mechanism itself does not impose a resolution floor at the lattice period, and the attainable resolution remains governed by spectral resolution and channel visibility.

\subsubsection{Detection of first-order tunneling processes}\label{sec:detection}
To resolve lowest-order gapless tunneling
with lattice-site spatial resolution,
the measurement must combine sufficient
frequency resolution with a frequency
window covering the relevant excitations.
In our scheme, the required evolution time is set by the characteristic trap-induced energy scale $\alpha$.
Setting $\Delta=1$ and $\delta x\simeq1$,  Eq.~\eqref{eq:time_spatial_resolution} yields
\begin{align}
\label{Eq.10}
    t_e \approx \frac{2\pi \hbar}{\alpha} = \frac{2\pi \hbar}{m \omega_{\rm 1D}^2 a^2},
\end{align}
for arbitrary atom number $N$ and trap strength $\alpha$.
For $\alpha=\alpha_0$, this corresponds to approximately $125\,\mathrm{ms}$, easily attainable in present-day experiments. A shorter observation time can be used
when a coarser spatial resolution is
sufficient. 
Moreover, the sampling requirement follows from the Nyquist condition. For $N_t$ uniformly spaced samples over $t_e$, the sampling interval is $\delta t= t_e/N_t$, and the highest resolvable angular frequency is $\omega_{\mathrm{Ny}}=\pi/\delta t$. Covering excitations up to energy $E_{\max}$ therefore requires
\begin{align}
N_t\gtrsim\frac{E_{\max}t_e}{\pi\hbar}.
\end{align}
For lowest-order gapless tunneling, $E_{\max}\simeq\alpha x_{\max}$, where $x_{\max}$ is the largest relevant tunneling midpoint distance from the trap center. Hence,
the number of sampling points should satisfy
\begin{align}
    N_t\gtrsim \alpha \frac{N}{2} \frac{t_e}{\pi \hbar},
\end{align}
where $N/2$ corresponds approximately to the largest possible distance over which a superfluid region can extend in the system.
Additionally, if one wants to detect the gapped tunneling effect in the BHM, the required spectral window extends to $E_{\max}\simeq U+\alpha x_{\max}$ and the condition becomes
\begin{align}
    N_t\gtrsim \left(\alpha \frac{N}{2}+U\right) \frac{t_e}{\pi \hbar},
\end{align}
where $U$ is the on-site interaction
and approximates the characteristic
particle-hole excitation gap
in the considered regime.

\subsubsection{Detection of higher-order tunneling processes}
For the detection of higher-order tunneling processes considered in the Fig.~\ref{fig:fig4} (a) and (b), the initial states are prepared with weaker harmonic confinements corresponding to
$\alpha_i=0.02\alpha_0$ and $0.01\alpha_0$
respectively, while the post-quench trap is kept at 
$\alpha_f=\alpha_0$. To achieve single-site spatial resolution, the required evolution time is still determined by Eq.~(\ref{Eq.10}).
However, the number of sampling points must be increased significantly. In order to resolve the full set of sub-bands associated with tunneling processes up to the highest order $\Delta_{\max}=L$, it requires $E_{\max}\lesssim\alpha_f Lx_{\max}$, and the Nyquist condition becomes
\begin{align}
    N_t\gtrsim \alpha \frac{N}{2} \frac{t_e}{\pi \hbar} L.
\end{align}
For the specific examples shown in Fig.~\ref{fig:fig4} (a) and (c), this corresponds to $t_e=125\,{\rm ms}$, and, respectively,
$N_t=200$ and $N_t=300$.
In practice, higher-order tunneling excitations can be detected with a shorter evolution time $t_e$ and less sampling number $N_t$, since the higher-order spectral structures themselves already encode lattice-scale information about the spatial extent $L$ of the superfluid region. The reduced evolution time mainly increases the uncertainty in the extracted center position $s_{\rm mid}$, while leaving the determination of $L$ robust.

\section{Conclusion}

In this work, we have devised an energy and momentum-resolved tunneling-probe microscopy scheme based on quench spectroscopy.
The quench spectral function exhibits characteristic energy and momentum features, which reveal transfer processes with different intrinsic energy costs and transfer distances.
This allows to associate spectral branches to regions supporting either gapped or ungapped excitations, and reveal their spatial locations.
Quench spectroscopy provides the necessary information to this task beyond that available from a static momentum distribution by making excitation energies accessible to measurement.
For an identified tunneling channel, the known potential relates its excitation energy to its spatial origin, while the momentum dependence provides information about its transfer distance.
This connection relates spatial discrimination to spectral resolution and thus to the duration of coherent observation rather than in-situ spatial resolution. Moreover, it provides additional information about characteristic excitations at different locations. This is leveraged to establish a map of phase regions coexisting in trapped systems. 
Hence, tunnelling microscopy establishes a route to investigate the spatial organization of microscopic particle transfer using global quenches and time-resolved momentum measurements, providing a complementary spectroscopic perspective on inhomogeneous quantum matter.

Our study provides analytical arguments and numerical simulations of both the Bose-Hubbard and Fermi-Hubbard models, which establish a common framework for interpreting gapless, gapped, and higher-order tunneling responses. These results demonstrate the applicability of the scheme across bosonic and fermionic systems.
We have also devised an intuitive real-space visualization algorithm to sketch the coexisting phase regions, which show how tunneling spectra retain spatial information even when individual lowest-order branches remain unresolved.

This scheme can be extended to various other systems. In particular, the encoding mechanism imposes no intrinsic resolution floor at the lattice period, motivating investigations of intracell tunneling in lattices with additional spatial structure. More complex environments offer further opportunities to examine how interactions, statistics, and spatial inhomogeneity shape tunneling. These include disordered and quasiperiodic systems~\cite{Smith_NP_2016,gautier-2Dquasicrystal-2021,zhu2023,yao-boseglass-2020}, systems with long-range interactions~\cite{Landig2016,tanzi2019,bottcher2019,chomaz2019,cevolani2018,schneider2021}, $\mathrm{SU}(N)$ Fermi-Hubbard models~\cite{laird2017,taie2012}, anyon Hubbard models~\cite{keilmann2011}, multiband lattices~\cite{li2016,wirth2011}, and Bose-Fermi mixtures~\cite{sengupta2007b,sanpera2004,lous2018}. State-selective detection~\cite{hart2015,jordens2008} and band-mapping techniques~\cite{greiner2002,spielman2007,Qihuang2023} could help distinguish component- and band-dependent tunneling channels, while extensions to higher dimensions would broaden the spatial structures accessible to investigation. The framework thus opens a route to probing the microscopic processes underlying quantum phases and nonequilibrium phenomena in interacting quantum matter.

\acknowledgments
This research was supported by the National Natural Science Foundation of China (Grants No. 12674611) and the National Key Research and Development Program of China (Grant No. 2021YFA1400900, 2021YFA0718300).
L.S.P acknowledges funding from the Agence Nationale de la Recherche under projects QuanTEdu-France (No. ANR-CMAQ-002 France 2030) and QUTISYM (No. ANR-23-PETQ-0002), and HPC resources from GENCI-TGCC (Grant No. A0200510300).

\appendix
 
\section{Initial-state information in post-quench spectra}
\label{AppendixA}

The post-quench spectrum is governed by the final Hamiltonian, yet it retains information about the spatial organization of the initial state. Here we relate the exact spectral representation to a local excitation description appropriate when the quench preserves the character of the contributing local backgrounds. The initial configuration selects the spatial support of the active channels; in an inhomogeneous potential, this selection determines which position-dependent excitation energies contribute to the response.

\subsection{Exact spectral representation}

Let $\Omega$ denote the spatial domain, with volume $L^D$, and set $\hbar=1$. For the final eigenstates $\hat H_f\ket n=E_n^f\ket n$, write $\rho_i^{nn'}=\bra n\hat\rho_i\ket{n'}$. We define the momentum-resolved observable
\begin{align}
\label{eq:app_observable}
\hat B_{\bm k}
=\frac{1}{L^D}
\int_\Omega d^D\bm x\,d^D\bm y\,
e^{-i\bm k\cdot(\bm x-\bm y)}
\hat O_1^\dagger(\bm x)\hat O_2(\bm y).
\end{align}
For $\hat O_1=\hat O_2=\hat\psi$, this gives the momentum distribution $\hat n_{\bm k}=\hat\psi_{\bm k}^\dagger\hat\psi_{\bm k}$, with $\hat\psi_{\bm k}=L^{-D/2}\int_\Omega d^D\bm x\,e^{i\bm k\cdot\bm x}\hat\psi(\bm x)$. A sum over components is included for spin-summed measurements. Thus $\bm k$ is the Fourier wavevector of the measured observable and does not require translational invariance.

With $\mathcal M_{nn'}(\bm k)=\bra n\hat B_{\bm k}\ket{n'}$, the time-dependent expectation is
\begin{align}
\langle\hat B_{\bm k}(t)\rangle_i
=\sum_{n,n'}\rho_i^{n'n}\mathcal M_{nn'}(\bm k)
e^{i(E_n^f-E_{n'}^f)t}.
\end{align}
Using the convention $S(\bm k,\omega)=\int dt\,e^{-i\omega t}\langle\hat B_{\bm k}(t)\rangle_i$ gives
\begin{align}
\label{Eq.A6}
S(\bm k,\omega)
=2\pi\sum_{n,n'}\rho_i^{n'n}\mathcal M_{nn'}(\bm k)
\delta\!\left[\omega-(E_n^f-E_{n'}^f)\right].
\end{align}
The zero-frequency contribution is omitted when comparing with the displayed QSFs, and a finite observation window broadens the delta peaks. Equation~\eqref{Eq.A6} is exact: the final Hamiltonian determines the transition frequencies, while the initial density matrix determines the coherences entering the response.

In a weak-quench expansion around the final ground state, the leading response probes excitations above that state~\cite{villa2019}. A small parameter change, however, need not produce a large overlap between the initial and final global ground states. Changes accumulated over many sites, including shifts of phase boundaries, can suppress this overlap while local states remain close within regions whose phase character is preserved. We therefore use a local weak-excitation description rather than assume that the full initial state is dominated by the final ground state.

\subsection{Local excitations and momentum selection}

Within the local-density approximation (LDA), the locally homogeneous reference problem at position $\bm\xi$ uses the final parameters and chemical potential $\mu_f(\bm\xi)=\mu_f-V_f(\bm\xi)$. For a reference background associated with the initial local configuration, we define the local excitation dispersion
\begin{align}
\label{eq:app_local_dispersion}
\epsilon_\lambda^f(\bm p;\bm\xi)
=E_{\lambda,\bm p}^{f,\mathrm{loc}}(\bm\xi)
-E_0^{f,\mathrm{loc}}(\bm\xi).
\end{align}
Here $E_0^{f,\mathrm{loc}}$ is the reference energy, $\lambda$ labels the excitation branch, and $\bm p$ is the momentum of the locally homogeneous problem. Following this branch with the final parameters assumes that the quench does not substantially change the relevant local background. The relation between $\bm p$ and the measured $\bm k$ must still be established through the observable matrix elements.

Introduce the center and relative coordinates $\bm X=(\bm x+\bm y)/2$ and $\bm R=\bm x-\bm y$. We factor the transition matrix elements as
\begin{align}
\bra n\hat O_1^\dagger(\bm x)\ket m
&=u_{nm}(\bm x)e^{i\bm\kappa_1\cdot\bm x},
\nonumber\\
\bra m\hat O_2(\bm y)\ket{n'}
&=v_{mn'}(\bm y)e^{-i\bm\kappa_2\cdot\bm y},
\label{eq:app_transition_envelopes}
\end{align}
where $\bm\kappa_1$ and $\bm\kappa_2$ are transition-dependent wavevectors. This factorization alone imposes no approximation. Interpreting $u_{nm}$ and $v_{mn'}$ as slowly varying envelopes additionally requires the selected wavevectors to represent the dominant local components.

The phase product is $e^{-i\bm Q\cdot\bm X+i\bm K\cdot\bm R}$, with $\bm Q=\bm\kappa_2-\bm\kappa_1$ and $\bm K=(\bm\kappa_1+\bm\kappa_2)/2$. Defining
\begin{align}
\mathcal A_{nn'm}(\bm X,\bm R)
&=u_{nm}(\bm X+\bm R/2)
v_{mn'}(\bm X-\bm R/2),
\nonumber\\
\widetilde{\mathcal A}_{nn'm}(\bm q,\bm s)
&=\int d^D\bm X\,d^D\bm R\,
\mathcal A_{nn'm}(\bm X,\bm R)
e^{-i\bm q\cdot\bm X-i\bm s\cdot\bm R},
\label{eq:app_envelope_transform}
\end{align}
with the envelope set to zero outside the physical domain, gives
\begin{align}
\label{eq:app_inhomogeneous_qsf}
S(\bm k,\omega)
=\frac{2\pi}{L^D}\sum_{n,n',m}
&\rho_i^{n'n}
\widetilde{\mathcal A}_{nn'm}
(\bm Q,\bm k-\bm K)
\nonumber\\
&\times\delta\!\left[\omega-(E_n^f-E_{n'}^f)\right].
\end{align}
The spatial envelopes therefore replace exact momentum selection by a finite-width distribution. If their Fourier transforms are concentrated near the origin, the dominant contributions satisfy
\begin{align}
\label{eq:app_momentum_selection}
\bm Q\simeq0,
\qquad
\bm K\simeq\bm k.
\end{align}
The two selection widths are controlled separately by the envelope dependence on the center and relative coordinates. Evaluating the remaining spectral factors at these central values additionally requires them to vary weakly across the corresponding momentum widths.

In the homogeneous limit, $\bm\kappa_1=\bm P_m-\bm P_n$ and $\bm\kappa_2=\bm P_m-\bm P_{n'}$, where $\bm P_n$ is the many-body momentum. The spatial integrals then recover $\bm P_n=\bm P_{n'}$ and $\bm P_m-\bm P_n=\bm k$. Equation~\eqref{eq:app_inhomogeneous_qsf} retains the broadening of these selection rules in the trapped system.

\subsection{Initial-state support and tunneling-energy encoding}

We now express the leading response in terms of neutral excitation channels. Let $\ket{\Omega_i^f}$ denote an effective reference assembled from the local backgrounds selected by the initial configuration, with excitation parameters evaluated for the final Hamiltonian. It serves to define the local channel matrix elements and is not assumed to approximate the full initial many-body state in global overlap. We choose normalized channels
\begin{align}
\label{eq:app_neutral_channels}
\ket c=\hat X_c^\dagger\ket{\Omega_i^f},
\qquad
\hat X_c\ket{\Omega_i^f}=0,
\qquad
\langle c|c'\rangle=\delta_{cc'},
\end{align}
where $c$ includes the branch, internal, momentum, and spatial-support labels. These channels may describe elementary or composite neutral excitations; each independent channel is counted once.

The local weak-excitation approximation retains the leading coherences $b_c=\langle\hat X_c^\dagger\rangle_i=O(\eta)$, where $\eta$ measures the local perturbation. For the Hermitian observable $\hat B_{\bm k}$ considered below, its channel matrix element is
\begin{align}
\mathcal M_c(\bm k)
&=\bra c\hat B_{\bm k}\ket{\Omega_i^f}
\nonumber\\
&=\frac{1}{L^D}\sum_m
\int_\Omega d^D\bm x\,d^D\bm y\,
e^{-i\bm k\cdot(\bm x-\bm y)}
\nonumber\\
&\quad\times
\bra c\hat O_1^\dagger(\bm x)\ket m
\bra m\hat O_2(\bm y)\ket{\Omega_i^f}.
\label{eq:app_channel_form_factors}
\end{align}
The intermediate-state expansion has the same spatial structure as Eq.~\eqref{eq:app_inhomogeneous_qsf}, so the envelope analysis also applies to these channel matrix elements. When an effective Hilbert space is used, the Hamiltonian and observable are represented consistently within it.

The leading observable expansion and locally stationary channel evolution are
\begin{align}
\hat B_{\bm k}
&\simeq B_0(\bm k)
+\sum_c\left[
\mathcal M_c(\bm k)\hat X_c^\dagger
+\mathcal M_c^*(\bm k)\hat X_c
\right],
\nonumber\\
[\hat H_f^{\mathrm{eff}},\hat X_c^\dagger]
&\simeq\varepsilon_c^f\hat X_c^\dagger,
\label{eq:app_channel_expansion}
\end{align}
where $B_0(\bm k)=\bra{\Omega_i^f}\hat B_{\bm k}\ket{\Omega_i^f}$. Terms contributing beyond leading order in the local response are omitted. The channel evolution assumes that mode mixing and background redistribution remain small over the observation window.

With $a_c(\bm k)=b_c\mathcal M_c(\bm k)$, the nonstationary response is $\delta B(\bm k,t)\simeq\sum_c[a_c(\bm k)e^{i\varepsilon_c^ft}+a_c^*(\bm k)e^{-i\varepsilon_c^ft}]$, giving
\begin{align}
\label{Eq.A7}
S(\bm k,\omega\neq0)\simeq2\pi\sum_c
\left[
a_c(\bm k)\delta(\omega-\varepsilon_c^f)
+a_c^*(\bm k)\delta(\omega+\varepsilon_c^f)
\right].
\end{align}
The initial configuration enters through both the coherences and the spatially supported channel matrix elements.

As an example of the connection to local dispersions, consider a two-quasiparticle channel. Label the constituent created by $\hat O_2(\bm y)$ as $(\lambda_1,\bm p_1)$ and that subsequently created by $\hat O_1^\dagger(\bm x)$ as $(\lambda_2,\bm p_2)$. Write $\bm p_1=\bm p+\bm Q/2$ and $\bm p_2=-\bm p+\bm Q/2$. For a locally zero-momentum reference and a single-quasiparticle intermediate state carrying $\bm p_1$, the transition wavevectors are $\bm\kappa_1\simeq-\bm p_2$ and $\bm\kappa_2\simeq\bm p_1$, yielding $\bm K\simeq\bm p$. Neglecting additional interactions between the constituents, and applying the narrow selections in Eq.~\eqref{eq:app_momentum_selection}, gives
\begin{align}
\varepsilon_c^f
&\simeq
\epsilon_{\lambda_1}^f(\bm p+\bm Q/2;\bm y)
+\epsilon_{\lambda_2}^f(-\bm p+\bm Q/2;\bm x)
\nonumber\\
&\simeq
\epsilon_{\lambda_1}^f(\bm k;\bm X-\bm R/2)
+\epsilon_{\lambda_2}^f(-\bm k;\bm X+\bm R/2).
\label{eq:app_measured_dispersion}
\end{align}
For a particle--hole channel generated by $\hat\psi^\dagger(\bm x)\hat\psi(\bm y)$, these labels correspond to the hole near $\bm y$ and the particle near $\bm x$, respectively.

The identification of measured and quasiparticle momenta requires the envelope conditions above. The energy-position encoding of a spatially supported tunneling channel does not require this narrow momentum selection. It follows instead from the density redistribution associated with the channel.

To isolate this contribution, write $\hat H_f=\hat H_{f,0}+\int_\Omega d^D\bm\xi\,[V_f(\bm\xi)-\mu_f]\hat n(\bm\xi)$, where $\hat H_{f,0}$ contains the kinetic and interaction terms. For a neutral channel, define
\begin{align}
\delta n_c(\bm\xi)
&=\bra c\hat n(\bm\xi)\ket c
-\bra{\Omega_i^f}\hat n(\bm\xi)\ket{\Omega_i^f},
\nonumber\\
\int_\Omega d^D\bm\xi\,\delta n_c(\bm\xi)&=0,
\nonumber\\
\varepsilon_{c,0}^f
&=\bra c\hat H_{f,0}\ket c
-\bra{\Omega_i^f}\hat H_{f,0}\ket{\Omega_i^f}.
\label{eq:app_neutrality}
\end{align}
Under the locally stationary channel approximation in Eq.~\eqref{eq:app_channel_expansion}, the channel energy is estimated by its energy expectation relative to the reference, giving
\begin{align}
\label{eq:app_neutral_energy_shift}
\varepsilon_c^f
\simeq\varepsilon_{c,0}^f
+\int_\Omega d^D\bm\xi\,V_f(\bm\xi)\delta n_c(\bm\xi).
\end{align}
The uniform chemical potential cancels by neutrality. This expression decomposes the full channel energy; it does not add a further potential shift to a local dispersion that already includes the confinement.

For a channel transferring $\Delta n$ particles from a region centered at $\bm y$ to one centered at $\bm x$, write $\delta n_c(\bm\xi)\simeq\Delta n[f_{\bm x}(\bm\xi)-f_{\bm y}(\bm\xi)]$, with both distributions normalized to unity. Approximating their potential averages by the values at their centers yields
\begin{align}
\label{eq:app_general_transfer_energy}
\varepsilon_c^f
\simeq\varepsilon_{c,0}^f
+\Delta n[V_f(\bm x)-V_f(\bm y)].
\end{align}
The intrinsic term excludes the explicit external-potential contribution, while its value and the available channels depend on the local backgrounds.

The processes considered in the main text correspond to $\Delta n=1$. Denoting their intrinsic particle--hole cost by $E_{ph,c}^f$, and taking harmonic confinement $V_f(\bm\xi)=\alpha_f|\bm\xi|^2/2$, we obtain
\begin{align}
E_{\mathrm{tun},c}^f(\bm y\to\bm x)
&\simeq E_{ph,c}^f+V_f(\bm x)-V_f(\bm y)
\nonumber\\
&=E_{ph,c}^f+\alpha_f\bm X\cdot\bm R.
\label{eq:app_center_relative_encoding}
\end{align}
In one dimension, setting $y=i$, $x=j$, $\Delta=j-i$, and $i_{\mathrm{mid}}=(i+j)/2$, with coordinates in lattice units, gives
\begin{align}
E_{\mathrm{tun},c}^f(i,j)
&\simeq E_{ph,c}^f(i,j)+\alpha_f\Delta i_{\mathrm{mid}},
\nonumber\\
E_{\mathrm{gapless}}^f(i,j)
&\simeq\frac{\alpha_f}{2}(j^2-i^2),
\nonumber\\
E_{\mathrm{gapped}}^f(i,j)
&\simeq U_f+\frac{\alpha_f}{2}(j^2-i^2).
\label{eq:app_gapless_gapped_result}
\end{align}
The last two expressions use $E_{ph,c}^f\simeq0$ for the low-energy gapless channels, neglecting their residual intrinsic dispersion, and $E_{ph,c}^f\simeq U_f$ for the strong-coupling gapped channels.

The spatial Fourier factor of a contribution connecting $i$ and $j$ is $e^{-ik(j-i)}$. Under the symmetry conditions specified in the main text, the corresponding terms combine into $\cos[k(j-i)]$. This geometric dependence follows directly from the observable and does not require identifying the measured $k$ with a quasiparticle momentum.

The initial configuration thus selects the local backgrounds, spatially supported channels, and coherences contributing to Eq.~\eqref{Eq.A7}. Because the channel energies vary with position, this selection shapes the contributing energy ranges, branches, and spectral boundaries. The spectrum consequently retains information about the initial phase landscape, while the energy-position mapping is governed by the final confinement, consistent with the numerical comparison in Appendix~\ref{SM.3}.

\section{Correlations, momentum distributions, and quench spectra}
\label{app:fourier_relations}

The one-body correlation function $G_{ij}(t)=\langle\hat a_i^\dagger(t)\hat a_j(t)\rangle$ determines the lattice momentum distribution through
\begin{align}
n(k,t)=\sum_{i,j}e^{ika(i-j)}G_{ij}(t).
\end{align}
In a trapped system, $G_{ij}(t)$ depends on both sites. Defining the distance-resolved sum $G_1(r,t)=\sum_{i:\,i,i+r\in\Lambda}G_{i,i+r}(t)$, where $r=j-i$ and $\Lambda$ denotes the lattice, gives
\begin{align}
n(k,t)=\sum_r e^{-ikar}G_1(r,t).
\end{align}
This regrouping does not require translational invariance.

Hermiticity implies $G_1(-r,t)=G_1^*(r,t)$. For the reflection-symmetric configurations considered here, $G_1(r,t)$ is real. Combining opposite separations and writing $C_\Delta(t)=G_1(\Delta,t)$ therefore yields
\begin{align}
n(k,t)=N+2\sum_{\Delta\geq1}\cos(ka\Delta)C_\Delta(t),
\end{align}
where $N=\sum_iG_{ii}(t)$ is conserved.

The QSF follows by Fourier transforming the time-dependent part of the momentum distribution:
\begin{align}
S(k,\omega)
&=\int_0^{t_e}dt\,e^{-i\omega t}
[n(k,t)-\overline{n(k)}]
\nonumber\\
&=2\sum_{\Delta\geq1}\cos(ka\Delta)
\int_0^{t_e}dt\,e^{-i\omega t}
[C_\Delta(t)-\overline{C_\Delta}],
\end{align}
where the overline denotes averaging over the observation interval $t_e$, and $\hbar=1$. Thus the momentum harmonics encode pair separations, while the frequency spectrum resolves their temporal oscillations. The figures display $|S(k,\omega)|$, with the modulus taken after the Fourier transform. For spin-summed fermionic measurements, the same relations apply after summing $G_{ij}(t)$ over spin components.

\section{Numerical methods}
\label{app:numerical}
We compute the initial ground states using DMRG~\cite{white1992,schollwock2011} and the subsequent dynamics using TEBD, as implemented in TeNPy~\cite{tenpy2024}. The maximum matrix-product-state bond dimension is $\chi_{\max}=500$ for both the BHM and FHM, following the methodology of Ref.~\cite{villa2019, yu2025}. For the BHM, the local occupation is truncated to $n=0,\ldots,n_{\max}$ with $n_{\max}=8$.

The lattice-depth dependence of the Hubbard parameters is estimated using the deep-lattice expressions~\cite{jaksch1998,zwerger2003},
\begin{align}
\frac{J}{E_r}
&\simeq
\frac{4}{\sqrt{\pi}}
\left(\frac{V_x}{E_r}\right)^{3/4}
e^{-2\sqrt{V_x/E_r}},
\\
\frac{U}{E_r}
&\simeq
4\sqrt{2\pi}\frac{a_s}{\lambda}
\left(\frac{V_x}{E_r}\right)^{3/4},
\label{eq:lattice_parameters}
\end{align}
where $\lambda=1064\,\mathrm{nm}$ is the lattice-laser wavelength, $a_s=100.4a_0$, and $a_0$ is the Bohr radius. These expressions determine the initial and final values of $J$ and $U$ for the lattice-depth quenches. The same parameterization is used for the FHM, with $a_s$ specifying the interaction between opposite-spin fermions.

For the BHM, we check convergence by increasing the cutoffs to $\chi_{\max}=1500$ and $n_{\max}=10$. The resulting spectra exhibit negligible changes, supporting convergence of the reported tunneling features with respect to both the bond dimension and the local occupation cutoff.

\section{Implementation of the heuristic reconstruction}
\label{app:reconstruction}

The reconstruction in Fig.~\ref{fig:fignx} combines the spatial envelope of the gapless response with MI intervals inferred from the gapped spectrum. The input is a momentum cut $I(\omega)=|S(k_0,\omega)|$. Throughout this appendix, $\hbar=1$, spatial coordinates are measured in units of $a$, and the final trap curvature is $\alpha=\alpha_0$. The central-region classification and the maximum MI filling $N_{\max}$ are supplied together with the assumed wedding-cake ordering.

The low-energy contribution is mapped to position through
\begin{align}
W(x)=I_{\mathrm{gl}}(\alpha|x|),
\end{align}
where reflection symmetry is imposed for the configurations considered here. The omitted zero-frequency value is replaced by a nearby positive-frequency value for display. The resulting envelope represents the spatial distribution of the gapless tunneling response.

The gapped contribution is symmetrized about $U$,
\begin{align}
\label{eq:appendix_symmetrization}
\widetilde I_s(\omega)
=\frac{I_{\mathrm g}(\omega)+I_{\mathrm g}(2U-\omega)}{2},
\end{align}
using interpolation on a grid centered at $U$ and retaining only frequencies for which both terms are available. Boundary peaks are mapped to radial positions using $|x|=|\omega-U|/\alpha$.

To identify the intervening gapless intervals, we locate peaks and valleys on each side of $U$. Valleys within $|\omega-U|\leq(5\mathcal C+1)\alpha_0$ are excluded, where $\mathcal C=1$ for an SF center and $\mathcal C=0$ for an MI center. If the central classification is not supplied, the implementation uses the empirical criterion $I_{\mathrm{gl}}(\Delta\omega)>I_{\mathrm{gl}}(2\Delta\omega)$ to select $\mathcal C=1$, and sets $\mathcal C=0$ otherwise, with $\Delta\omega$ the frequency-grid spacing.

The retained valleys are counted outward from $U$, independently on each wing. For every even-numbered valley, the nearest peaks on its two sides delimit an interval excluded from the MI assignment. These intervals are mapped to radial positions, and overlapping intervals are merged. For an SF center, the interval from the origin to the nearest resolved off-center boundary peak is also excluded; this peak is identified before applying the valley exclusion window. These indexing rules implement the alternating SF-MI structure of the examples considered here.

Lattice sites in the excluded intervals receive $T(x_i)=0$. The remaining segments are assigned integer plateau labels, starting from $N_{\max}$ and decreasing by one after each intervening gapless interval, with a minimum of zero. A central SF interval does not decrease the label of the first MI plateau. Reflection symmetry imposes $T(-x_i)=T(x_i)$. These labels specify the assumed plateau fillings rather than occupations extracted from spectral amplitudes.

The resulting phase landscape is displayed as a one-dimensional chain. An orange color band represents the relative gapless response, while uniform purple bands mark contiguous intervals with $T(x_i)>0$. Black-outlined white circles indicate lattice sites, rather than individual particles. The colors do not encode local occupations. The initial density $n(x)$, obtained independently from the DMRG ground state, is plotted below as a spatial reference and is not used to determine the spectral boundary positions.

\section{Approach of quenching trap}
\label{SM.3}

\begin{figure}
    \centering
    \includegraphics[width=1\linewidth]{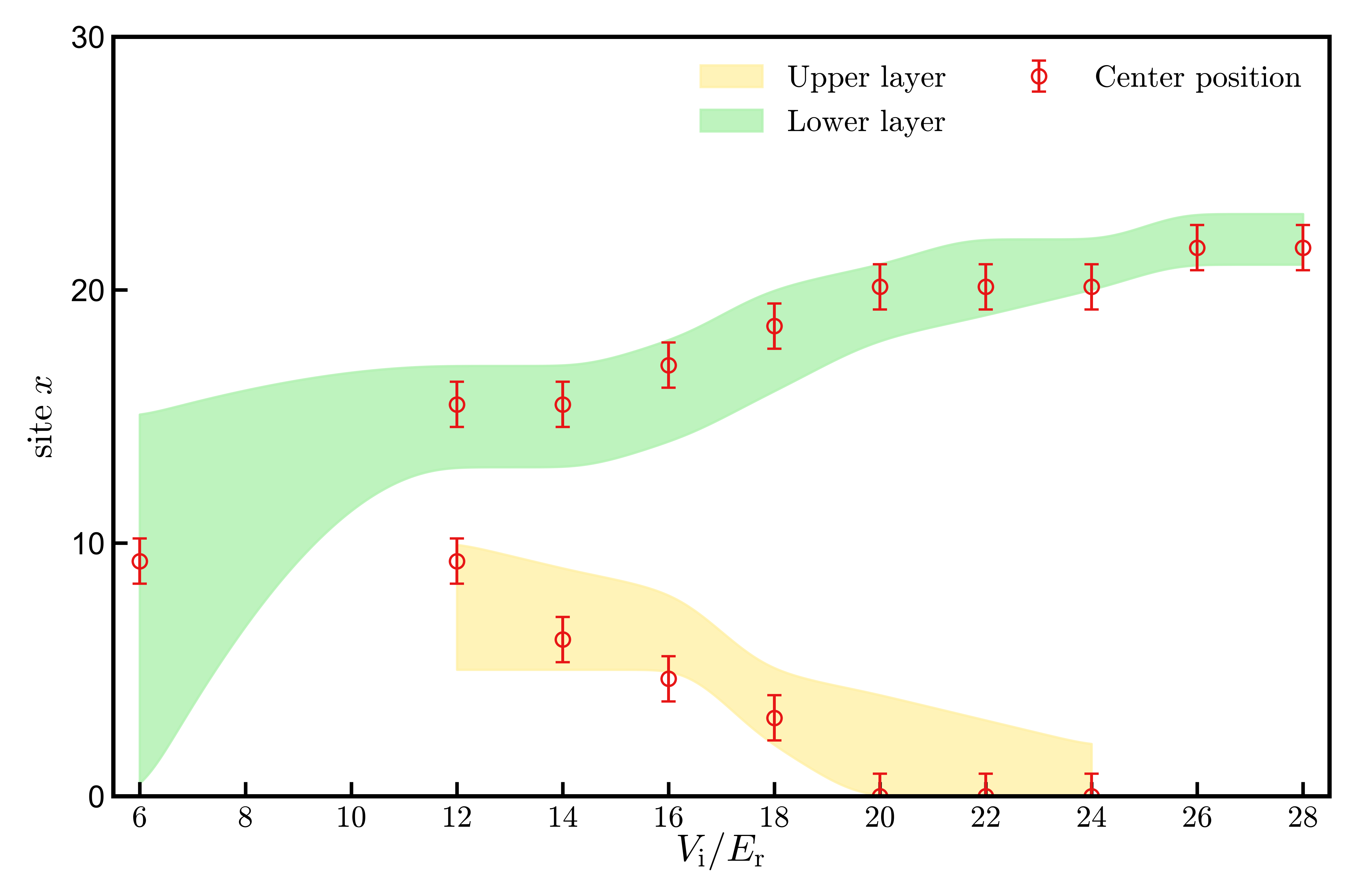}
    \caption{
    Spatial origins of gapless tunneling signals
    following a trap quench.
    The confined Bose-Hubbard system is initially
    prepared with $N=43$ particles and trap strength
    $\alpha_0=0.004E_r$ at different lattice depths
    $V_i$.
    The trap strength is then suddenly increased
    to $\alpha=1.1\alpha_0$, while the lattice
    depth remains unchanged.
    Red circles show the positions inferred from
    the lowest-order gapless peak energies through
    $x_{\mathrm{pk}}=\hbar\omega_{\mathrm{pk}}/\alpha$,
    using the post-quench trap strength.
    Error bars indicate the spatial uncertainty
    associated with the finite energy resolution.
    Green and yellow shaded regions denote the
    lower and upper SF layers of the initial
    density profiles, respectively.
    The agreement between the inferred positions
    and the corresponding SF regions supports
    the gapless tunneling interpretation
    of the trap-quench response.
    }
    \label{fig:figS3}
\end{figure}

\begin{figure*}
    \centering
    \includegraphics[width=0.9\linewidth]{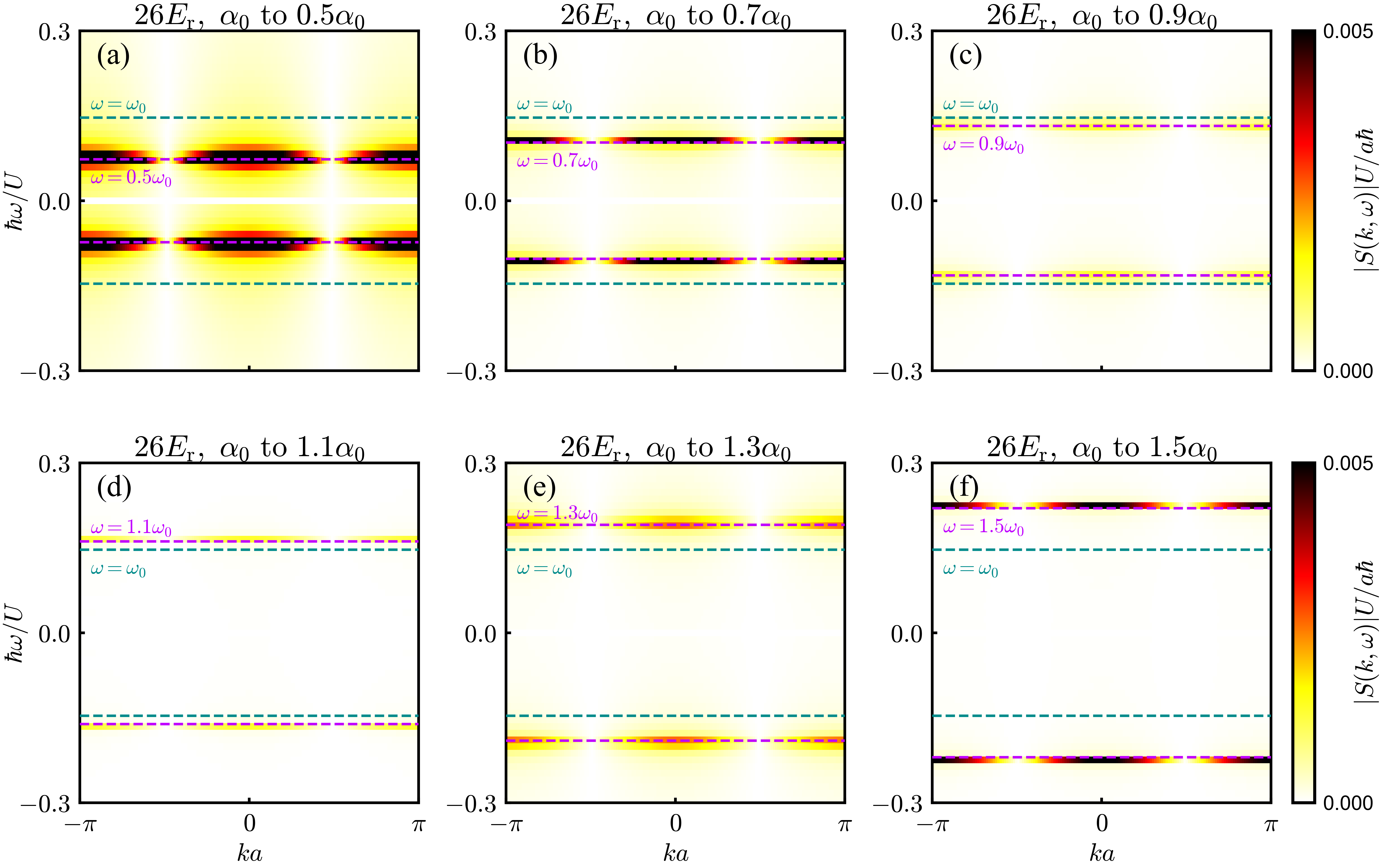}
    \caption{
    Tuning gapless tunneling spectra through
    the trap-quench amplitude.
    QSFs of the confined Bose-Hubbard model
    for a fixed initial state with $N=43$,
    lattice depth $V_i=26E_r$, and trap strength
    $\alpha_0=0.004E_r$.
    The trap strength is quenched to
    $\alpha=\xi\alpha_0$, with
    $\xi=0.5$, $0.7$, $0.9$, $1.1$, $1.3$,
    and $1.5$ in panels (a)-(f), respectively,
    while the lattice depth remains unchanged.
    Cyan dashed lines mark the reference
    frequencies $\pm\omega_0$, defined by
    $\hbar\omega_0=\alpha_0s_{\mathrm{mid}}$,
    where $s_{\mathrm{mid}}$ is the center
    coordinate of the initial SF region
    on the positive side of the trap.
    Magenta dashed lines indicate the predicted
    frequencies $\pm\xi\omega_0$.
    The dominant low-energy features follow
    this scaling, consistent with the
    energy-position encoding governed by
    the post-quench confinement.
    All panels use the same color scale,
    showing the enhanced spectral response
    for larger quench amplitudes
    $|\xi-1|$ over the range considered.
    }
    \label{fig:figS3_2}
\end{figure*}

In the Hamiltonian like Eq.(\ref{Eq.8})(\ref{Eq.9}), another experimentally accessible parameter that can be quenched is the trapping potential $V_{\rm ext}(i)$. Notably, since $V_{\rm ext}(i)$ enters directly into the excitation energies probed by the QSF, quenching the trap provides a convenient way to shift the spectral peak positions. This allows one to make otherwise weak low-energy signals visible, reduce the uncertainty in peak extraction, or enhance the signal-to-noise ratio in the experiments.

To demonstrate the accuracy and robustness of this quenching strategy, we perform quench calculations over a broad parameter range of the Bose-Hubbard model.
Specifically, we fix the particle number to $N=43$ and consider different lattice depths, while keeping all quenches identical: the system is prepared in the ground state with trap strength $\alpha_0=0.004E_r$ and subsequently quenched to $\alpha=1.1\alpha_0$. Using Eq.(\ref{Eq.6}) with the post-quench trap strength $\alpha$, we extract the center positions of the SF blocks from the QSF, which are summarized in Fig.~\ref{fig:figS3}. Compared with Fig.~\ref{fig:fig3} in the main text, the extracted positions exhibit a smaller error bar, while still remaining in excellent agreement with the initial density configurations over a wide parameter regime.

We further examine QSFs obtained by quenching to different final trap strengths. Fig.~\ref{fig:figS3_2} shows a representative set of results at lattice depth $V_{\rm i}=26\Er$, where the system is quenched from an initial trap $\alpha_0$ to various final traps $\alpha=\xi \alpha_0$. We find that the peak positions obey a simple scaling relation 
\begin{align}
\omega&=\xi \omega_0, \\ \hbar\omega_0&=\alpha_0 s_{\rm mid},
\end{align}
where $s_{\rm mid}$ denotes the center site of the SF block in this configuration. In addition, the signal intensity increases with the quench amplitude, providing an alternative knob for controlling the visibility of the QSF signals.

This trap-quench strategy also enables access to signals under extreme conditions. For instance, when the SF block in a wedding-cake initial state becomes very long, realizing such a configuration requires an extremely weak harmonic trap $\alpha$. In this case, a direct lattice quench would produce excitation energies $\omega \propto \alpha$ that are very small, necessitating prohibitively long evolution times 
\begin{align}
t_e> t_{\rm signal} = \pi/\omega \propto \alpha^{-1}
\end{align}
to resolve the signal. A more practical solution is therefore to quench to a much stronger trap, as employed in Sec.~\ref{sec:higher_order}, which shifts the excitation energies to experimentally accessible scales while preserving the underlying tunneling physics.

\section{Finite temperature effect}
\label{SM.5}

Finite temperature affects the tunneling response through thermal occupation of the initial many-body states. To examine its role, we consider an initial thermal density matrix,
\begin{align}
\hat\rho_i
=\frac{1}{Z_i}\sum_l e^{-\beta E_l^i}
|l\rangle_i\,{}_i\langle l|,
\end{align}
where $|l\rangle_i$ are the eigenstates of the pre-quench Hamiltonian with eigenenergies $E_l^i$, $\beta=(k_{\mathrm B}T)^{-1}$, and $Z_i=\sum_l e^{-\beta E_l^i}$. Expanding these states in the post-quench eigenbasis,
\begin{align}
|l\rangle_i=\sum_n U_{ln}|n\rangle_f,
\end{align}
gives
\begin{align}
\rho_i^{n'n}
=\frac{1}{Z_i}\sum_l e^{-\beta E_l^i}
U_{ln'}U_{ln}^{*}.
\end{align}

Substituting these matrix elements into Eq.~\eqref{Eq.A6}, and retaining the $\hbar=1$ convention of Appendix~\ref{AppendixA}, gives
\begin{align}
S(\bm k,\omega)
&=\frac{2\pi}{Z_i}\sum_{l,n,n'}
e^{-\beta E_l^i}U_{ln'}U_{ln}^{*}
\mathcal M_{nn'}(\bm k)
\nonumber\\
&\qquad\times
\delta\!\left[\omega-(E_n^f-E_{n'}^f)\right]
\nonumber\\
&=\sum_{n,n'}\mathcal F_{nn'}^f(\bm k;\beta)
\delta\!\left[\omega-(E_n^f-E_{n'}^f)\right],
\end{align}
where $\mathcal F_{nn'}^f$ includes the thermal occupations, the overlaps between the initial and final eigenstates, and the observable matrix elements. For a fixed post-quench Hamiltonian, temperature changes the contributions of the allowed transitions, while the underlying many-body energy differences remain unchanged. Characteristic tunneling energies can therefore still be identified provided that the corresponding features remain sufficiently resolved. For unresolved groups of branches, changes in their relative weights may also shift the resulting spectral maxima.

Finite temperature also affects the initial wedding-cake structure by rounding the density plateaus and their boundaries. At sufficiently low temperatures, the spatial arrangement of regions with gapless and gapped density excitations can remain distinguishable, allowing the tunneling response to retain information about their locations.

The relevant temperature scales are set in part by the energy gaps protecting the density plateaus, such as the Mott or band gaps. The condition
\begin{align}
k_{\mathrm B}T\ll\Delta_{\mathrm{typical}},
\end{align}
where $\Delta_{\mathrm{typical}}$ denotes a characteristic gap associated with the plateau structure, provides a qualitative criterion for suppressing thermal excitations within the plateaus. The applicability of the spatial reconstruction additionally requires that the boundaries and the associated spectral features remain discernible. Under these conditions, the same energy-position encoding can be used to extract spatial information at finite temperature.


\bibliographystyle{revtex}
\bibliography{biblio-HY}

\end{document}